\documentclass[aps, prd, onecolumn, tightenlines, notitlepage, superscriptaddress, nofootinbib, preprintnumbers, floatfix,showkeys,11pt,altaffilletter]{revtex4-2}
\usepackage{upgreek}

\usepackage[official]{eurosym}
\usepackage[normalem]{ulem}
\usepackage{amstext}
\usepackage{graphicx}
\graphicspath{{figuresv2/}}
\usepackage{ulem}
\usepackage[version=4]{mhchem}
\usepackage[utf8]{inputenc}
\usepackage{fontawesome}
\usepackage{yfonts}
\usepackage{physics}
\usepackage{scalerel}

\pdfoutput=1
\usepackage{comment}
\usepackage{epsfig,amsfonts,mathrsfs,multirow}
\usepackage{latexsym,graphicx,slashed,color,enumerate,url,cancel,gensymb}
\usepackage{textcomp}

\usepackage{mathtools}

\usepackage[x11names]{xcolor}
\usepackage[colorlinks,pdfstartview=FitV,breaklinks=true]{hyperref}
\usepackage{booktabs}
\usepackage{adjustbox}
\usepackage{textgreek} % To add greek letters to the text
\usepackage{caption, subcaption} % Better figure customization

\DeclareCaptionJustification{fulljustified}{%
  \leftskip=0pt \rightskip=0pt \parfillskip=0pt plus 1fil}
\usepackage{float}

\usepackage{lmodern}
\usepackage{ae,aecompl}
\usepackage{appendix}
\usepackage{orcidlink}
\usepackage{nccmath} % Provides command \medmath
\usepackage{textcomp}
\allowdisplaybreaks


\def\cevns{{CE\textnu NS}}
\def\eves{E\textnu ES}

\definecolor{magenta(dye)}{rgb}{0.79, 0.08, 0.48}
\definecolor{byzantium}{rgb}{0.44, 0.16, 0.39}

\def\ang#1{{ \langle #1 \rangle}}

\makeatletter
    \newcommand{\colorboxed}[3][white]{\fcolorbox{#2}{#1}{\m@th$\displaystyle#3$}}
\makeatother

\AtBeginDocument{\hypersetup{citecolor=magenta(dye),linkcolor=magenta(dye),urlcolor=magenta(dye)}}

\begin{document}
%\sloppy

\title{{\Large Neutrino Magnetic Moments from the Next Supernova \\ in Future Xenon Detectors}}

\author{Ana Luisa Foguel}
\email{ana.foguel@unibo.it}
\affiliation{Dipartimento di Fisica e Astronomia, Universit\`a di Bologna, Via Irnerio 46, 40126, Italy}
\affiliation{INFN, Sezione di Bologna, Viale Berti Pichat 6/2, 40127, Bologna, Italy}

\author{Christoph A. Ternes}
\email{christoph.ternes@lngs.infn.it}
\affiliation{Gran Sasso Science Institute, Viale F. Crispi 7, L’Aquila, 67100, Italy}
\affiliation{Istituto Nazionale di Fisica Nucleare (INFN), Laboratori Nazionali del Gran Sasso, 67100 Assergi, L’Aquila (AQ), Italy
}

\begin{abstract}
The observation of neutrinos from the next Galactic core-collapse supernova will provide a unique opportunity to investigate neutrino properties beyond the Standard Model. In this work, we explore the sensitivity of future xenon-based dark matter detectors to neutrino magnetic moments using both nuclear and electronic recoil signals. 
Considering different numerical simulations of supernova neutrino emission, we investigate the dependence of the projected sensitivity on the supernova distance, detector target mass, and detection threshold, accounting for uncertainties in the supernova neutrino emission and detector response.
We further investigate the relation between the effective magnetic moment probed by supernova neutrinos and the fundamental electromagnetic dipole moments.
Finally, we investigate the impact of neutrino magnetic moments on the reconstruction of supernova properties and the robustness of their determination in the presence of non-standard neutrino electromagnetic interactions.
\end{abstract}
\maketitle
\tableofcontents

\section{Introduction}

The observation of neutrino oscillations, first established with atmospheric neutrinos by Super-Kamiokande~\cite{Fukuda:1998mi} and subsequently confirmed with solar neutrinos~\cite{Ahmad:2002jz}, shows that at least two neutrino masses are nonzero. This opens the possibility for neutrinos to also exhibit electromagnetic properties~\cite{Schechter:1981hw,Giunti:2014ixa,Giunti:2024gec}, in particular electric and magnetic dipole moments.
In the minimal extension of the Standard Model (SM) with right-handed neutrino fields and Dirac mass terms, diagonal neutrino magnetic moments (NMMs) are generated at the one-loop level~\cite{Fujikawa:1980yx,Pal:1981rm,Shrock:1982sc}, but their predicted values are many orders of magnitude below the sensitivity of current and near-future experiments. Other extensions of the SM, however, predict larger, possibly testable, values for the NMM, see e.g. Ref.~\cite{Babu:2020ivd}. 
In general, the electromagnetic dipole interactions of neutrinos are described by a complex matrix combining their magnetic and electric dipole moments, $\lambda = \mu - i \epsilon$.
In the mass basis, the matrices $\mu$ and $\epsilon$ are Hermitian for Dirac neutrinos, while for Majorana neutrinos they also need to be antisymmetric. Consequently, for Majorana neutrinos diagonal moments vanish and only transition moments between different mass eigenstates are allowed~\cite{Giunti:2014ixa}. 
The presence of electromagnetic dipole interactions can affect the propagation of neutrinos through magnetic fields, leading to spin or spin-flavor precession, and can also modify the detection cross-section for elastic neutrino-electron scattering (\eves) and coherent elastic neutrino-nucleus scattering (\cevns).

Spin and spin-flavor precession have been extensively studied in the context of supernova (SN) neutrinos~\cite{Lim:1987tk,Akhmedov:1988uk,Akhmedov:1992ea,Akhmedov:2003fu,Kopp:2022cug,Jana:2022tsa,Sasaki:2023sza,Ehrhardt:2026fis,Fiorillo:2026xkk} and solar neutrinos~\cite{Likhachev:1990ki,Torrente-Lujan:1998mhr,Torrente-Lujan:2003xfu,Akhmedov:2022txm}, see also the references therein. 
However, they rely on the knowledge of the strength and configuration of the magnetic field along the neutrino trajectory, which are often very poorly constrained. For this reason, limits are sometimes presented in terms of the product $\mu B$, where $B$ denotes the magnetic field strength~\cite{Akhmedov:2022txm}. Stringent constraints on NMMs have also been obtained from considerations of stellar evolution and energy loss in astrophysical environments, see, e.g., Refs.~\cite{Ayala:1998qz,Corsico:2014mpa,Capozzi:2020cbu}. 

Unlike spin and spin-flavor precession probabilities, neutrino scattering cross sections do not depend on astrophysical magnetic fields.
The presence of NMMs induces an enhancement of the {\eves} and {\cevns} cross sections at low recoil energies, making experiments with low detection thresholds particularly sensitive to these interactions. Constraints have been derived from measurements of solar neutrinos through electronic recoils at Borexino~\cite{Borexino:2017fbd,Coloma:2022umy} and at dark matter direct detection experiments, such as XENONnT~\cite{XENON:2022ltv,XENON:2023cxc,XENONCollaboration:2026xfz}, PandaX-4T~\cite{PandaX:2022ood,PandaX:2024cic}, LZ~\cite{LZ:2022lsv}, and DarkSide-50~\cite{Chen:2026wld}, see Refs.~\cite{A:2022acy,AtzoriCorona:2022jeb,Khan:2022bel,Giunti:2023yha,Demirci:2025poc,DeRomeri:2026tzh}.
Complementary constraints have been obtained using data from reactor experiments such as GEMMA~\cite{Beda:2012zz}, TEXONO~\cite{TEXONO:2006xds}, and CONUS~\cite{CONUS:2022qbb}.
In addition, {\cevns} data from solar neutrinos~\cite{XENON:2024ijk,PandaX:2024muv} have been used to constrain NMMs in Ref.~\cite{DeRomeri:2024hvc}. Similar analyses have been performed using data from reactor antineutrinos at Dresden-II, CONUS+, and TEXONO~\cite{Colaresi:2022obx,Ackermann:2025obx,TEXONO:2024vfk}, see Refs.~\cite{AtzoriCorona:2022qrf,Coloma:2022avw,DeRomeri:2025csu,AtzoriCorona:2025ygn,Li:2025pfw,Ahmed:2026knn,Demirci:2026wlo}, and accelerator neutrinos at the COHERENT experiment~\cite{COHERENT:2021xmm,COHERENT:2020iec,COHERENT:2024axu}, see Refs.~\cite{AtzoriCorona:2022qrf,DeRomeri:2022twg,Coloma:2022avw,Ahmed:2026knn}.

It is important to note that these scattering experiments are not directly sensitive to the individual entries of the matrix $\lambda$, but rather to effective combinations of them. These combinations depend on the flavor composition of the neutrino flux at production and on the flavor evolution of neutrinos between production and detection. 
Therefore, experiments using different neutrino sources provide complementary information on the fundamental electromagnetic properties of neutrinos. This is often overlooked in the literature, see the recent discussion in Ref.~\cite{Ternes:2025lqh}. Moreover, unlike some of the constraints derived from spin and spin-flavor precession, for a given incident active neutrino fluence, the bounds on effective NMMs obtained from neutrino scattering are independent of the Dirac or Majorana nature of neutrinos, although their interpretation in terms of the fundamental dipole moments differs. It is therefore of interest to explore the sensitivity to NMMs using neutrinos from different sources than those discussed above. 

For this reason, in this work we investigate the sensitivity to NMMs using neutrinos from core-collapse supernovae. During the collapse and subsequent evolution of the proto-neutron star, the majority of the gravitational binding energy is released in the form of neutrinos and antineutrinos of all flavors, with energies ranging from a few to several tens of MeV~\cite{Mirizzi:2015eza}.
The flavor composition of the neutrino flux can be modified by flavor conversion induced by interactions with matter and by neutrino-neutrino interactions in the dense stellar environment. As in the case of solar neutrinos, supernova neutrinos arrive at Earth as an incoherent mixture of mass eigenstates due to the large distances traveled.

While the observation of neutrinos from SN1987A was limited to a few neutrino detectors, the next Galactic core-collapse supernova will be observable by a large variety of experiments, including dark matter direct detection experiments. 
The large target masses and low detection thresholds aimed for in next-generation dark matter experiments make them particularly promising for the detection of supernova neutrinos. In particular, the flavor independence of the SM {\cevns} cross section allows these experiments to probe the total active neutrino fluence, providing information complementary to that obtained at conventional neutrino observatories. 
The potential of such experiments to detect supernova neutrinos through {\cevns} was pointed out more than two decades ago~\cite{Horowitz:2003cz}. Since then, dedicated sensitivity studies have been performed for future dark matter experiments using NaI targets~\cite{Ko:2022pmu}, argon targets~\cite{DarkSide20k:2020ymr}, and xenon targets~\cite{Lang:2016zhv}. Here, we focus on the detection of supernova neutrinos at the future XLZD experiment~\cite{XLZD:2024nsu}, considering both nuclear and electronic recoil signals to assess its sensitivity to NMMs.
We investigate the relation between the effective NMM probed by supernova neutrinos and the fundamental electromagnetic dipole moments. We also investigate the impact of NMMs on the reconstruction of the supernova properties, assessing the robustness of their determination in the presence of non-standard neutrino electromagnetic interactions.

This paper is organized as follows. In Sec.~\ref{sec:SNsignal}, we describe our modeling of the supernova neutrino signal using both analytic pinched spectra and numerical simulations. In Sec.~\ref{sec:Nusignal}, we introduce the relevant neutrino interactions in xenon detectors. We first discuss the Standard Model contributions from coherent elastic neutrino-nucleus scattering and elastic neutrino-electron scattering, followed by the additional contributions induced by a neutrino magnetic moment. We then derive the expected event rates and describe our treatment of the detector response, including energy resolution and detection efficiency. In Sec.~\ref{sec:stat}, we present the statistical framework used to extract the neutrino magnetic-moment limits. Our results and their implications are discussed in Sec.~\ref{sec:results}. Finally, we summarize our conclusions in Sec.~\ref{sec:conclusions}.

%%%%%%%%%%%%%%%%%%%%%%%%%%%%%%%%%%%%%%%%%%%%%%%%%%%%%%
%%%%%%%%%%%%%%%%%%%%%%%%%%%%%%%%%%%%%%%%%%%%%%%%%%%%%%

\section{Supernova neutrino signal} 
\label{sec:SNsignal}

Core-collapse supernovae are among the most intense transient sources of neutrinos in the MeV energy range: about 99\% of the gravitational binding energy released in the collapse, $\sim 3\times 10^{53}$~erg, is carried away by neutrinos. Although such events are expected to occur in the Milky Way at a rate of $1.63 \pm 0.46$ per century~\cite{Rozwadowska:2020nab}, the only supernova neutrino detection to date is that of SN1987A in the Large Magellanic Cloud, when about two dozen events were recorded by the Kamiokande-II, IMB, and Baksan experiments~\cite{Kamiokande-II:1987idp,Bionta:1987qt,Alekseev:1987ej,Alekseev:1988gp}.
Given the substantial increase in target mass and the improved detection capabilities of current and future experiments, the next Galactic supernova could shed light not only on the astrophysical features of the extreme supernova environment but also on neutrino properties such as the magnetic moment.

To assess the sensitivity of future xenon detectors to a neutrino magnetic moment, we first model the neutrino emission from a core-collapse supernova. In Sec.~\ref{sec:pinched}, we introduce the pinched-thermal, or alpha-fit, parametrization used to describe the energy distribution of each neutrino flavor~\cite{Keil:2002in,Tamborra:2012ac}. In Sec.~\ref{sec:SNsim}, we combine this parametrization with the time-dependent luminosities and energy moments provided by numerical simulations with different progenitor masses and nuclear equations of state. The resulting time-integrated, flavor-dependent fluences constitute our central supernova signal predictions.

\subsection{Pinched spectral parametrization}  
\label{sec:pinched}

Supernova neutrinos are emitted with approximately thermal energy distributions. However, energy-dependent neutrino decoupling and transport inside the proto-neutron star generally produce spectra that differ from an ideal thermal distribution. These deviations can be described using the pinched-thermal, or alpha-fit, parametrization~\cite{Keil:2002in,Tamborra:2012ac}. For a neutrino flavor $\nu_\beta$, the normalized energy distribution is written as
\begin{equation} \label{eq:pinched-spectrum}
 f_{\nu_\beta}
 \qty( E_\nu;  \langle E_{\nu_\beta}\rangle,\alpha_\beta) =
 \frac{1}{\langle E_{\nu_\beta}\rangle} \frac{(1+\alpha_\beta)^{1+\alpha_\beta}}{\Gamma(1+\alpha_\beta)}
 \qty(\frac{E_\nu}{\langle E_{\nu_\beta}\rangle})^{\alpha_\beta}
 \exp \qty[ -(1+\alpha_\beta) \frac{E_\nu}{\langle E_{\nu_\beta}\rangle}] \, ,
\end{equation}
where $\ang{E_{\nu_\beta}}$ is the mean neutrino energy and $\alpha_\beta$ is the pinching parameter. The distribution is normalized according to 
\begin{equation}
 \int_0^\infty f_{\nu_\beta}(E_\nu)\,\dd E_\nu=1 \, ,
 \qquad
 \int_0^\infty E_\nu f_{\nu_\beta}(E_\nu)\,\dd E_\nu =  \langle E_{\nu_\beta}\rangle .
\end{equation}
The intuition behind the spectral parametrization in Eq.~\eqref{eq:pinched-spectrum} is the following: For $\alpha_\beta=2$, the spectrum reduces to a Maxwell-Boltzmann energy distribution, $f(E_\nu)\propto E_\nu^2 \exp[-3E_\nu/\ang{E_\nu}]$. For a fixed mean energy, larger values of $\alpha_\beta$ produce a narrower, more pinched spectrum, whereas smaller values produce a broader, or anti-pinched, spectrum. This behavior follows directly from the relative spectral variance, which for the distribution in Eq.~\eqref{eq:pinched-spectrum} is given by
\begin{equation}\label{eq:pinched-variance}
 \frac{ \ang{ E_{\nu_\beta}^2} - \ang{E_{\nu_\beta}}^2 }{\ang{E_{\nu_\beta}}^2 }  = \frac{1}{1+\alpha_\beta}.
\end{equation}

\subsection{Numerical simulations}  
\label{sec:SNsim}

\begin{table}[t!]
    \centering
    \setlength{\tabcolsep}{8pt}
    
    \begin{tabular}{lccc}
        \hline\hline
        Model & $M_{\rm prog}$ & Nuclear EoS & Available flavors \\
        \hline
        M11 LS220 & $11.2\,M_\odot$ & LS220
        & $\nu_e,\bar{\nu}_e,\nu_x$ \\
        M27 LS220 & $27\,M_\odot$ & LS220
        & $\nu_e,\bar{\nu}_e,\nu_x$ \\
        M20 SFHo  & $20\,M_\odot$ & SFHo
        & six individual species \\
        \hline\hline
    \end{tabular}
    \caption{ \label{tab:snmodels} Core-collapse supernova simulations considered in this work. The masses refer to the zero-age main-sequence progenitor masses.}
\end{table}

\begin{figure}[t!]
%\begin{center}
\includegraphics[width=\textwidth]{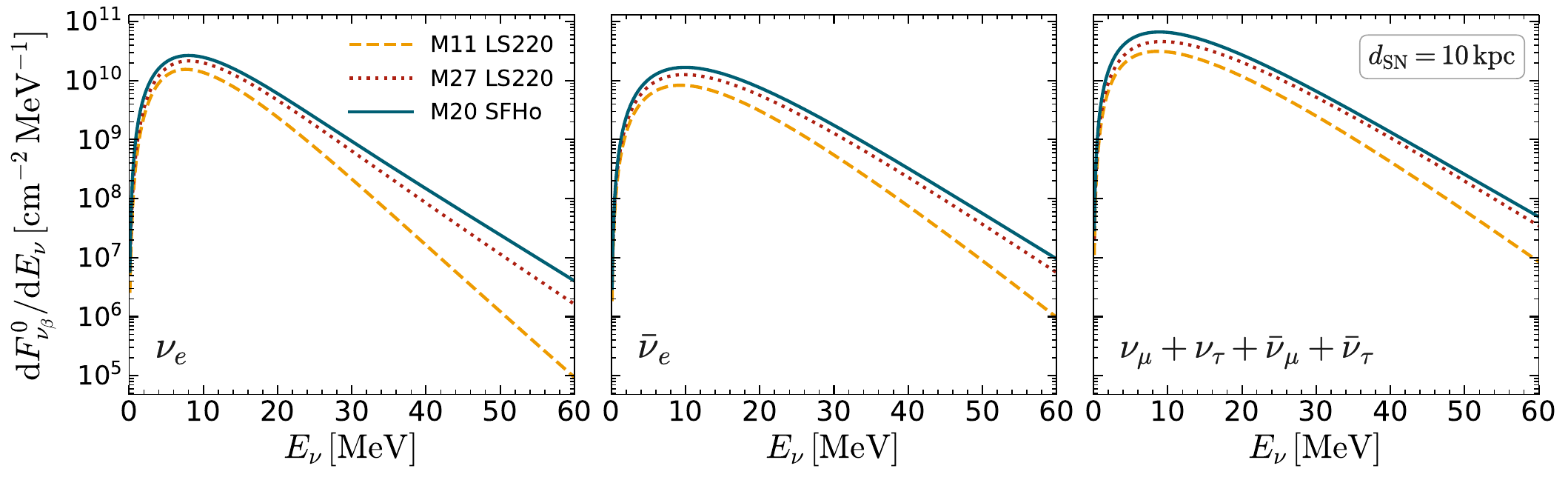}
%\end{center}
\caption{\label{fig:sn_fluences} Time-integrated differential fluences $\dd F_{\nu_\beta}^0/\dd E_\nu$ for $\nu_\beta=\nu_e$ (left), $\nu_\beta=\bar{\nu}_e$ (middle), and the sum of the four heavy-lepton components, $\nu_\mu+\nu_\tau+\bar{\nu}_\mu+\bar{\nu}_\tau$ (right), as a function of the neutrino energy $E_\nu$. The fluences are evaluated at a fixed supernova distance of $d_{\rm SN}=10\,\mathrm{kpc}$ using the M11 LS220 (dashed orange), M27 LS220 (dotted red), and M20 SFHo (solid blue) numerical simulations.}
\end{figure}

For our baseline predictions, we use time-dependent neutrino-emission data from core-collapse supernova simulations performed with the \textsc{Prometheus-Vertex} framework and made available through the Garching Core-Collapse Supernova Archive~\cite{garching}. We consider three representative supernova models. The models denoted M11 LS220 and M27 LS220 correspond to the collapse of non-rotating progenitors with zero-age main-sequence masses of $11.2\,M_\odot$ and $27\,M_\odot$, respectively. Their progenitor structures are taken from Ref.~\cite{Woosley:2002zz}, and the simulations employ the Lattimer-Swesty nuclear equation of state with an incompressibility modulus of $K=220\,\mathrm{MeV}$, hence LS220~\cite{Lattimer:1991nc}. We additionally consider the M20 SFHo model, based on a $20\,M_\odot$ progenitor and the SFHo nuclear equation of state~\cite{Steiner:2012rk}. This simulation includes muons in the thermodynamics of the stellar medium and implements the relevant neutrino interactions involving muons within a six-species neutrino-transport treatment~\cite{Bollig:2017lki}. The main properties of the adopted simulations are summarized in Table~\ref{tab:snmodels}.
For each neutrino species $\nu_\beta$, the simulation files provide the post-bounce time $t$, the luminosity $L_{\nu_\beta}(t)$, the mean energy $\langle E_{\nu_\beta}(t)\rangle$, and the second energy moment $\langle E_{\nu_\beta}^2(t)\rangle$. The neutrino signal is extracted at a radius of $500\,\mathrm{km}$, and the tabulated quantities are given in the frame of a stationary observer at infinity. Since the neutrino magnetic-moment sensitivity analysis does not use the time structure of the burst, we integrate the neutrino emission over the complete time interval covered by each simulation. The relevant quantity is therefore the time-integrated differential fluence, namely the number of neutrinos crossing a unit area per unit neutrino energy. For a supernova at a distance $d_{\rm SN}$, it is given by
\begin{equation}\label{eq:fluence}
 \frac{\dd F^0_{\nu_\beta}}{\dd E_\nu} (E_\nu;d_{\rm SN}) =  \frac{1}{4\pi d_{\rm SN}^{2}}  \int \dd t \, \frac{L_{\nu_\beta}(t)}       {\ang{E_{\nu_\beta}}(t)}  f_{\nu_\beta}(E_\nu,t) \, ,
\end{equation}
where $f_{\nu_\beta}(E_\nu,t)$ denotes the normalized distribution of Eq.~\eqref{eq:pinched-spectrum}, evaluated at each post-bounce time as $f_{\nu_\beta}(E_\nu;\ang{E_{\nu_\beta}}(t),\alpha_\beta(t))$. The "0" in the superscript indicates that flavor conversion is not yet taken into account. The pinching parameter $\alpha_\beta(t)$ is determined from the tabulated first and second energy moments using Eq.~\eqref{eq:pinched-variance}. Figure~\ref{fig:sn_fluences} shows the time-integrated differential fluence as a function of the neutrino energy for a supernova at the reference distance $d_{\rm SN}=10\,\mathrm{kpc}$. The left and middle panels show the electron-neutrino and electron-antineutrino components, respectively, while the right panel shows the sum of the four heavy-lepton components, $\nu_\mu$, $\nu_\tau$, $\bar{\nu}_\mu$, and $\bar{\nu}_\tau$. The different colors and line styles identify the supernova simulations, as indicated in the legend. In the M11 and M27 LS220 simulations, the tabulated $\nu_x$ component represents one heavy-lepton species, with the same spectrum assumed for all four heavy-lepton species. For these two models, the right panel therefore displays four times the corresponding time-integrated differential fluence.

\subsection{Supernova flavor conversion} \label{sec:flavor-conv}

The flavor-resolved fluences extracted from the numerical simulations still need to propagate through the remaining stellar mantle and envelope before leaving the star. During this propagation, the matter potential modifies the neutrino propagation eigenstates and can produce MSW flavor conversion. Here we adopt the standard three-flavor adiabatic MSW prescription and neglect collective and fast flavor-conversion phenomena, as well as Earth-matter effects. In the adiabatic approximation, a neutrino remains in the same instantaneous matter eigenstate as the stellar density decreases. Upon leaving the star, this matter eigenstate continuously becomes a vacuum mass eigenstate. Over the supernova--Earth distance, the different mass eigenstates propagate as an incoherent mixture. The probability that a neutrino produced in the source flavor component $\alpha$ is detected through flavor $\beta$ can therefore be written as
\begin{equation} \label{eq:sn-transition-probability}
 P_{\alpha\beta}  =  \sum_i  P_{\alpha i}^{\rm SN}  |U_{\beta i}|^2,
\end{equation}
where $P_{\alpha i}^{\rm SN}$ describes the MSW mapping between the source component $\alpha$ and the vacuum mass eigenstate $\nu_i$, while $|U_{\beta i}|^2$ is the corresponding PMNS projection onto the detection flavor $\beta$. 

We define the source heavy-lepton fluences separately for neutrinos and antineutrinos as
\begin{equation}\label{eq:source-heavy-fluences}
 \begin{aligned}
  \frac{\dd F^0_{\nu_x}}{\dd E_\nu}  &=   \frac{\dd F^0_{\nu_\mu}}{\dd E_\nu}+\frac{\dd F^0_{\nu_\tau}}{\dd E_\nu} \, ,   \\
  \frac{\dd F^0_{\bar\nu_x}}{\dd E_\nu} &=  \frac{\dd F^0_{\bar\nu_\mu}}{\dd E_\nu}+\frac{\dd F^0_{\bar\nu_\tau}}{\dd E_\nu} \, .
 \end{aligned}
\end{equation}
Assuming maximal atmospheric mixing ($\sin^2\theta_{23}=0.5$) and neglecting differences in the matter potentials of muon and tau neutrinos, the transition probabilities for the muon and tau sectors are identical, and the effective fluences at Earth are
\begin{equation}\label{eq:oscillated-fluences}
\begin{aligned}
 \frac{\dd F_{\nu_e}}{\dd E_\nu}  &=  p\,\frac{\dd F^0_{\nu_e}}{\dd E_\nu}  +\frac{1-p}{2}\frac{\dd F^0_{\nu_x}}{\dd E_\nu} \, , & \qquad  \frac{\dd F_{\bar\nu_e}}{\dd E_\nu}  &=  \bar p\,\frac{\dd F^0_{\bar\nu_e}}{\dd E_\nu}  +\frac{1-\bar p}{2}\frac{\dd F^0_{\bar\nu_x}}{\dd E_\nu} \, ,  \\
 \frac{\dd F_{\nu_x}}{\dd E_\nu}  &= (1-p)\frac{\dd F^0_{\nu_e}}{\dd E_\nu} +\frac{1+p}{2}\frac{\dd F^0_{\nu_x}}{\dd E_\nu} \, , & \qquad  \frac{\dd F_{\bar\nu_x}}{\dd E_\nu}  &= (1-\bar p)\frac{\dd F^0_{\bar\nu_e}}{\dd E_\nu}  +\frac{1+\bar p}{2}\frac{\dd F^0_{\bar\nu_x}}{\dd E_\nu} \, .
 \end{aligned}
\end{equation}
where $p$ and $\bar p$ correspond to the electron-neutrino and electron-antineutrino survival probabilities, respectively. In the adiabatic MSW limit, they are given by
\begin{equation}\label{eq:msw-probabilities}
\renewcommand{\arraystretch}{1.4}
 (p,\bar p)=
 \begin{dcases}
 (|U_{e3}|^2,|U_{e1}|^2)\sim(0.022,0.678) \, , & \text{normal ordering (NO)} \, ,\\
 (|U_{e2}|^2,|U_{e3}|^2)\sim(0.300,0.022) \, , & \text{inverted ordering (IO)} \, .
 \end{dcases}
\end{equation}

Summing the neutrino and antineutrino flavor components in Eq.~\eqref{eq:oscillated-fluences} shows that the total active fluence is conserved by flavor conversion. Consequently, observables that depend only on the total active fluence are insensitive to this conversion. This is the case, to an excellent approximation, for {\cevns}, whose neutral-current cross section at tree-level is flavor universal, as discussed in the following section. By contrast, SM {\eves} is flavor dependent and distinguishes neutrinos from antineutrinos, so its prediction must be evaluated using the converted fluences. Nevertheless, we find that the SM EvES contribution is sufficiently small that flavor conversion and the choice of mass ordering have a negligible impact on the final neutrino-magnetic-moment bound, as we demonstrate explicitly below.

The discussion so far using flavor-dependent fluences is appropriate for the description of the SM signal. For the interpretation of the effective NMM in terms of the fundamental electromagnetic dipole moments below, it is more convenient to work in the mass basis. The differential fluences of the individual mass eigenstates are given by 

\begin{equation}
    \frac{\dd F_{\nu_i}}{\dd E_\nu}=\sum_\alpha P_{\alpha i}^{\rm SN}\frac{\dd F_{\nu_\alpha}^0}{\dd E_\nu},
\qquad
\frac{\dd F_{\bar\nu_i}}{\dd E_\nu}=\sum_\alpha \bar P_{\alpha i}^{\rm SN}\frac{\dd F_{\bar\nu_\alpha}^0}{\dd E_\nu}
\end{equation}

As already mentioned in the introduction, neutrinos can experience interactions via magnetic moments during  propagation through magnetic fields. In the case of Dirac neutrinos this would lead to a conversion of neutrinos or antineutrinos into mostly sterile $\nu_R$ or $\overline{\nu}_L$ states. This could lead to a strong depletion in the signal observed in SN1987A~\cite{Barbieri:1988nh,Ayala:1999xn,Kuznetsov:2009we,Kuznetsov:2009zm,Fiorillo:2026xkk}. 
In this study, we focus only on Majorana neutrinos, where some of the strongest bounds derived in the literature do not apply. Transition magnetic moments can induce transitions $\nu_\alpha \to \overline{\nu}_\beta$, with $\beta\neq\alpha$. Such conversions conserve the combined fluence of active neutrinos and antineutrinos and therefore do not affect the SM {\cevns} signal. They could, however, change the flavor composition of the arriving flux for the {\eves} channel.
We have estimated that even in the most favorable case when all neutrinos arrive as $\nu_e$, the expected event count is at the level of $\mathcal{O}(10^{-3})$ for the Standard Model cross section considering M20 SFHo, a supernova at 10~kpc distance and a detector mass of 40~tonnes. 
Hence, the impact of spin-flavor precession on the SM signal can be safely neglected. Its impact on the electromagnetic contribution to the scattering rates will be discussed in the following section.

%%%%%%%%%%%%%%%%%%%%%%%%%%%%%%%%%%%%%%%%%%%%%%%%%%%%%%
%%%%%%%%%%%%%%%%%%%%%%%%%%%%%%%%%%%%%%%%%%%%%%%%%%%%%%

\section{Neutrino interactions in Xenon Detectors}  \label{sec:Nusignal}

In this section, we describe the interaction channels through which SN neutrinos can produce observable signals in xenon detectors. We first consider the relevant SM processes: {\cevns}, which produces nuclear recoils, and {\eves}, which produces electronic recoils. We then introduce the additional electromagnetic contributions induced by a neutrino magnetic moment. Using the supernova fluences described in the previous section, we derive the corresponding differential event rates. Finally, we account for detector-response effects, including energy resolution and detection efficiency, which map the underlying recoil spectra onto the observable reconstructed-energy distributions.

\subsection{Standard Model neutrino interactions}  \label{sec:SMsignal}

\subsubsection{Coherent elastic neutrino-nucleus scattering} 

The SM {\cevns} differential cross section with respect to the nuclear recoil energy $T_N$ is given by
\begin{equation}\label{eq:cevns-sm}
 \frac{\dd\sigma_{ \scaleto{CE \nu NS}{4pt}}^{ \scaleto{\rm SM}{5pt}}}{\dd T_N} = \frac{G_F^2m_N}{\pi}Q_W^2  \qty(1-\frac{m_N T_N}{2E_\nu^2})  F_W^2(T_N) \, ,
\end{equation}
where $G_F$ is the Fermi constant, $m_N$ is the nuclear mass, and $Q_W$ is the weak nuclear charge,
\begin{equation}\label{eq:weakc}
 Q_W = g_V^nN +  g_V^pZ \, ,
\end{equation}
with $N$ and $Z$ the number of neutrons and protons, respectively. At tree-level, the weak vector couplings for neutrons and protons are given by
\begin{equation}
    g_V^n = -1/2,\qquad g_V^p = 1/2 - 2\sin^2\theta_W,
\end{equation}
where the sine of the weak mixing angle in the $\overline{\mathrm{MS}}$ scheme~\cite{ParticleDataGroup:2026mpi} is given by $\sin^2\widehat{\theta}_W(0)=0.2386$ . The function $F_W(T_N)$ represents the nuclear form factor, which encodes the finite spatial distribution of the nuclear weak charge. In the fully coherent limit, $q\rightarrow0$, it satisfies $F_W(T_N)\rightarrow1$. At larger momentum transfer, the finite nuclear size leads to a partial loss of coherence and therefore suppresses the scattering cross section. Here we employ the Helm parametrization~\cite{Helm:1956zz,Vietze:2014vsa},
\begin{equation} \label{eq:helm}
     F_W(T_N)  = F_{\rm H}(T_N) \equiv 3 \, \frac{j_1(q r_n)}{q r_n} \exp\qty[-\frac{(qs)^2}{2}] \, ,
\end{equation}
where $j_1(x)$ is the spherical Bessel function of the first kind and order one, and $q=\sqrt{2 m_N T_N}$ is the magnitude of the momentum transfer. The effective nuclear-radius
parameter $r_n$ is defined by $r_n^2=c^2+\frac{7}{3}\pi^2a^2-5s^2$, with $c= (1.23 A^{1/3} - 0.60) \, \mathrm{fm}$, $a=0.52\ \, \mathrm{fm}$ and $s=0.90 \,  \mathrm{fm}$, where $A$ is the nuclear mass number.

\subsubsection{Elastic neutrino-electron scattering}

For incident neutrino flavor $\beta$, the SM {\eves} differential cross section with respect to the electron recoil energy $T_e$ is given by~\cite{Vogel:1989iv,Giunti:2023yha}
\begin{equation}\label{eq:eves-sm}
 \frac{\dd \sigma_{\scaleto{E\nu ES}{4pt}, \beta}^{\scaleto{\rm SM}{5pt}} }{\dd T_e}  = Z_{\rm eff}(T_e) \, \frac{G_F^2 m_e}{2\pi}  \qty[ (g_V^\beta + g_A^\beta)^2
 + (g_V^\beta-g_A^\beta)^2 \qty(1-\frac{T_e}{E_\nu})^2  -\left((g_V^\beta)^2-(g_A^\beta)^2\right)  \frac{m_eT_e}{E_\nu^2}] \, ,
\end{equation}
where $m_e$ is the electron mass. At tree level, the flavor-dependent neutrino couplings can be written as
\begin{align}
 g_V^{e}&=2\sin^2\theta_W+\frac{1}{2} \, , & g_A^{e} &=\frac{1}{2} \, , \\
 g_V^{\mu,\tau}&=2\sin^2\theta_W-\frac{1}{2} \, , &g_A^{\mu,\tau}&=-\frac{1}{2} \, .
\end{align}
For antineutrinos, $g_A^\beta\to-g_A^\beta$. The step-function $Z_{\rm eff}(T_e)$ accounts for the atomic binding of the target electrons and represents the effective number of electrons that can be ionized for an energy transfer $T_e$ calculated using the Hartree-Fock method~\cite{Chen:2016eab}.

\subsection{Neutrino magnetic-moment interactions} \label{sec:NMMsignal}

At low recoil energies, a NMM enhances the neutrino scattering cross sections. Since the interaction flips the neutrino chirality, its contribution does not interfere with the SM weak amplitude in the ultra-relativistic limit. The SM and NMM cross sections can therefore be added incoherently. For both {\cevns} and {\eves}, the new contribution can be written as~\cite{Vogel:1989iv}
\begin{equation}\label{eq:xsec-nmm}
 \frac{\dd\sigma^{ \scaleto{\rm NMM}{5pt}}}{\dd T}
 =   \qty(\frac{\mu_\nu}{\mu_B})^2 \, \frac{\pi\alpha_{\rm em}^2}{m_e^2} \qty(\frac{1}{T}-\frac{1}{E_\nu}) \,  \mathcal{F}(T) \, ,
\end{equation} 
where $\alpha_{\rm em}$ is the fine-structure constant and $T$ denotes the recoil energy of the target. The target-dependent response function is
\begin{equation}\label{eq:nmm-target-response}
 \mathcal{F}(T) =
 \begin{dcases}
  Z^2F_{\rm H}^2(T),
  & T=T_N \qquad \text{for {\cevns}} \, ,\\[2mm]
  Z_{\rm eff}(T),
  & T=T_e \qquad \text{for {\eves}} \, .
 \end{dcases}
\end{equation}
For {\cevns}, the photon couples coherently to the nuclear electric charge, giving the $Z^2$ enhancement. The relevant nuclear response is the proton charge form factor, which we approximate using the Helm parametrization $F_{\rm H}$ introduced in Eq.~\eqref{eq:helm}. 

In Eq.~\eqref{eq:xsec-nmm}, $\mu_\nu$ denotes the effective NMM, which depends on the fundamental electromagnetic dipole moments as well as on the properties of the incident neutrino fluence~\cite{Beacom:1999wx,Canas:2015yoa,AristizabalSierra:2021fuc,Ternes:2025lqh}.
In general, the effective NMM can be expressed in the mass basis as~\cite{Grimus:2000tq,Grimus:2002vb}

\begin{equation}
    \mu_\nu^2=
a_-^\dagger\lambda^\dagger\lambda a_-
+
a_+^\dagger\lambda\lambda^\dagger a_+,
\end{equation}
where $ a_-$ and $ a_+$ denote the negative- and positive-helicity neutrino amplitudes, and all quantities are expressed in the mass basis. 
Supernova neutrinos arrive at Earth as an incoherent mixture of mass eigenstates and the effective NMM probed by them is given by

\begin{equation}    
\mu_\nu^2(E_\nu)=
\frac{
\displaystyle\sum_i\left[
\frac{\dd F_{\nu_i}}{\dd E_\nu}
(\lambda^\dagger\lambda)_{ii}
+
\frac{\dd F_{\bar\nu_i}}{\dd E_\nu}
(\lambda\lambda^\dagger)_{ii}
\right]
}{
\displaystyle\sum_i\left[
\frac{\dd F_{\nu_i}}{\dd E_\nu}+
\frac{\dd F_{\bar\nu_i}}{\dd E_\nu}
\right]
}.
\end{equation}
For Majorana neutrinos, the matrix $\lambda$ is antisymmetric~\cite{Schechter:1981hw} and can be parametrized in terms of three complex parameters $\Lambda_i$ as

\begin{equation}
\lambda=
\begin{pmatrix}
0 & \Lambda_3 & -\Lambda_2\\
-\Lambda_3 & 0 & \Lambda_1\\
\Lambda_2 & -\Lambda_1 & 0
\end{pmatrix}.
\end{equation}
The effective NMM can then be expressed as

\begin{equation}
\mu_\nu^2(E_\nu)=
\sum_{i=1}^3 C_i(E_\nu)|\Lambda_i|^2,
\end{equation}
where we introduced

\begin{equation}
C_i(E_\nu)=1-
\frac{
\displaystyle\frac{\dd F_{\nu_i}}{\dd E_\nu}+
\frac{\dd F_{\bar\nu_i}}{\dd E_\nu}
}{
\displaystyle\sum_j\left[
\frac{\dd F_{\nu_j}}{\dd E_\nu}+
\frac{\dd F_{\bar\nu_j}}{\dd E_\nu}
\right]
}.
\end{equation}
These coefficients satisfy $0\leq C_i(E_\nu)\leq 1$ and $\sum_{i=1}^3C_i(E_\nu) = 2$. Note that in principle the effective NMM is energy dependent, even in the adiabatic MSW limit, due to the different spectral distributions of the individual neutrino components. 
In general, the coefficients $C_i(E_\nu)$ depend on the flavor and helicity evolution of neutrinos during propagation, and could therefore be affected by the presence of NMMs through spin-flavor precession. In the following, we neglect this effect and evaluate the coefficients using the mass-eigenstate fluences obtained assuming standard neutrino flavor evolution.
We have numerically verified that the coefficients $C_i$ vary between approximately 0.6 and 0.7 over the relevant neutrino energy range. The approximation $C_i\simeq 2/3$ therefore introduces an uncertainty of at most approximately 4\% in the inferred bounds on the fundamental transition moments.
Consequently, the effective NMM probed by supernova neutrinos is approximately energy independent and can be expressed as

\begin{equation}
\mu_\nu^2\simeq\frac{2}{3}\sum_{i=1}^3|\Lambda_i|^2
=\frac{2}{3}|\boldsymbol{\Lambda}|^2.
\end{equation}
Supernova neutrinos therefore provide approximately the same sensitivity to each of the three fundamental electromagnetic transition moments in the mass basis\footnote{Note that this relation becomes exact if the three fundamental transition moments have equal magnitude, independently of the mass-eigenstate composition of the incident incoherent neutrino fluence.}. In the following analysis, we will hence adopt an energy-independent effective NMM.

\subsection{Differential event rates} \label{sec:DiffEvtRate}

For a detection channel $c \in \{N, e\}$, corresponding to {\cevns} ($T = T_N$) and {\eves} ($T = T_e$), respectively, the differential number of events per unit target mass is
\begin{equation}\label{eq:dRdT}
 \frac{\dd R_c}{\dd T} = \frac{\dd R_c^{\scaleto{\rm SM}{5pt}}}{\dd T} + \frac{\dd R_c^{\scaleto{\rm NMM}{5pt}}}{\dd T} \, ,
 \qquad
 \frac{\dd R_c^{X}}{\dd T} = N_{\rm Xe} \sum_\beta \int_{E_{\nu,c}^{\min}(T)}^{\infty}
 \frac{\dd F_{\nu_\beta}}{\dd E_\nu}\,
 \frac{\dd\sigma_{c,\beta}^{X}}{\dd T}\, \dd E_\nu \, ,
\end{equation}
with $X = {\rm SM}, {\rm NMM}$. The sum runs over the six neutrino and antineutrino species, and $\dd F_{\nu_\beta}/\dd E_\nu$ is the time-integrated differential fluence obtained from the source fluences in Eq.~\eqref{eq:fluence}. The number of xenon atoms per tonne is $ N_{\rm Xe} = 10^6\,\mathrm{g} \, N_A /M_{\rm Xe} \simeq 4.6\times10^{27}\,\mathrm{tonne}^{-1}$, where $N_A$ is the Avogadro constant and $M_{\rm Xe}=131.29\,\mathrm{g\,mol^{-1}}$ is the molar mass of natural xenon. Since the fluence is integrated over the duration of the burst, Eq.~\eqref{eq:dRdT} gives the total number of events per unit recoil energy and per tonne of target mass expected from a single supernova at a distance $d_{\rm SN}$.

The minimum neutrino energy required to produce a recoil $T$ is
\begin{equation}\label{eq:minimum-neutrino-energy}
 E_{\nu,N}^{\min} (T_N) = \sqrt{\frac{m_N T_N}{2}} \, , \qquad
 E_{\nu,e}^{\min} (T_e) = \frac{1}{2}\qty(T_e + \sqrt{T_e^2 + 2 m_e T_e}) \, ,
\end{equation}
where the first expression is valid in the limit $T_N\ll m_N$. 

The SM {\cevns} cross section, Eq.~\eqref{eq:cevns-sm}, is flavor independent at tree level, and so is the NMM cross section, Eq.~\eqref{eq:xsec-nmm}, for a universal effective $\mu_\nu$ as adopted in Sec.~\ref{sec:NMMsignal}. For these contributions, the sum over neutrino flavor $\beta$ therefore involves only the total fluence, which is unaffected by flavor conversion. 
Only the SM {\eves} cross section depends on the neutrino species, and for this contribution we use the flavor-dependent fluences of Eq.~\eqref{eq:fluence}, including the
flavor conversion described in Sec.~\ref{sec:flavor-conv}.
Within our adopted effective NMM benchmark, the electromagnetic contributions to both {\cevns} and {\eves} are also insensitive to the redistribution of the active fluence induced by spin-flavor precession for Majorana neutrinos. 
Together with the negligible contribution of the SM {\eves} signal, this justifies neglecting spin-flavor precession in our numerical analysis.

\begin{figure}[t!]
%\begin{center}
\includegraphics[width=0.9\textwidth]{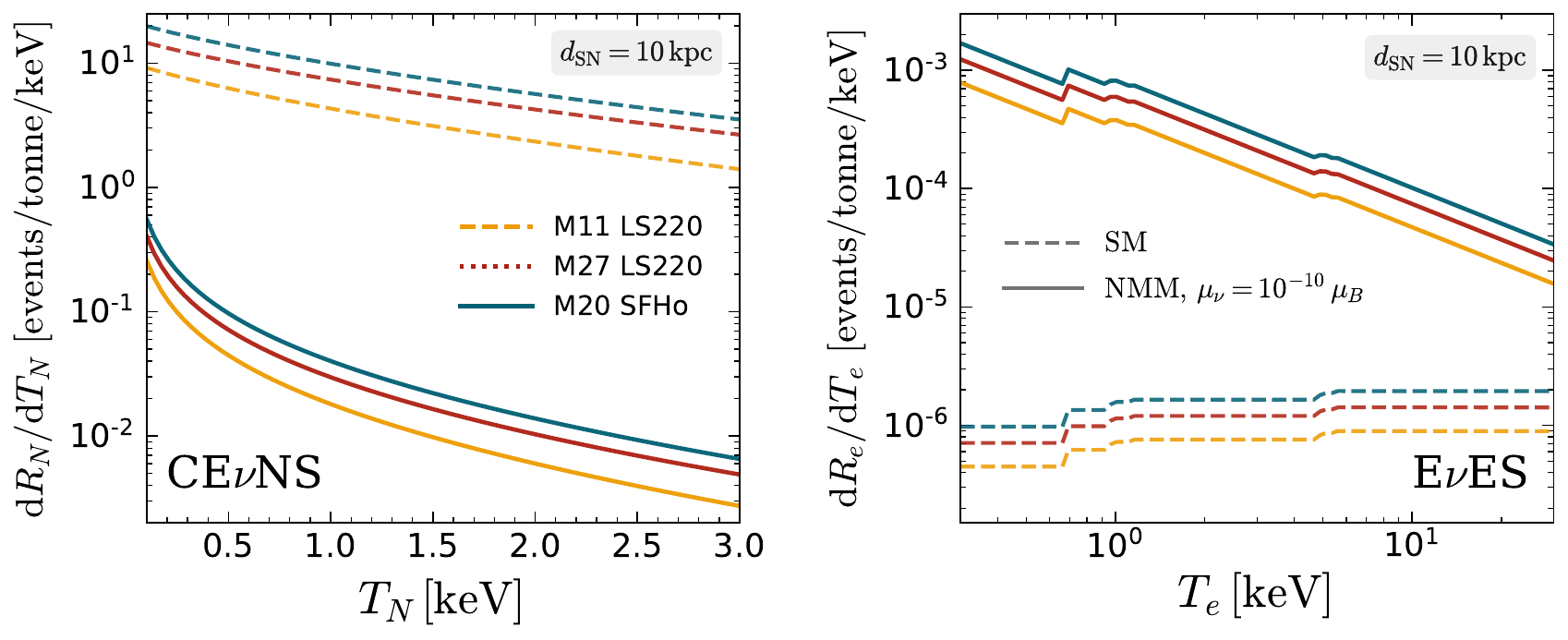}
%\end{center}
\caption{\label{fig:diffevntrate} Differential number of events, in counts per tonne per keV, as a function of the target recoil energy for {\cevns} (left panel) and {\eves} (right panel), considering a supernova at $d_{\rm SN}=10\,{\rm kpc}$. The dashed curves show the SM contribution, while the solid curves show the NMM contribution for $\mu_\nu=10^{-10}\,\mu_B$. The colors distinguish the supernova simulations: M11 LS220 (orange), M27 LS220 (red), and M20 SFHo (blue).}
\end{figure}

Figure~\ref{fig:diffevntrate} shows the differential number of events, $\dd R/\dd T$, for {\cevns} (left panel) and {\eves} (right panel) as a function of the target recoil energy, for a reference SN located at a distance $d_{\rm SN}=10\,{\rm kpc}$. We present separately the SM contribution (dashed curves) and the NMM contribution (solid curves), adopting the benchmark value $\mu_\nu=10^{-10}\,\mu_B$. The colors distinguish the different supernova simulations, as indicated in the labels. 
In both detection channels, the NMM contribution exhibits the characteristic enhancement toward low recoil energies. For {\cevns}, the SM contribution dominates throughout the recoil-energy range shown. For {\eves}, both contributions are considerably smaller, although the NMM contribution exceeds the SM prediction for the chosen benchmark magnetic moment. The discontinuities in the {\eves} spectra arise from the stepwise form of $Z_{\rm eff}(T_e)$, which accounts for the successive activation of xenon atomic-electron shells above their binding-energy thresholds.

\subsection{Detector response}  
\label{sec:DetResp}

Finally, we account for the finite energy resolution and detection efficiency of the detector. The finite resolution produces energy smearing, such that an event with true recoil energy $T_{\rm true}$ may be reconstructed with a different energy $T_{\rm rec}$. 
Following the detector-response prescriptions of Refs.~\cite{XENON:2020iwh,DARWIN:2020bnc,Schumann:2015cpa,Martinez-Mirave:2024hfd}, we model the energy smearing in each recoil channel using the Gaussian response kernel
\begin{equation}\label{eq:gaussian-response}
G_c(T_{\rm rec}\mid T_{\rm true})
=
\frac{1}{\sqrt{2\pi}\,\delta_c(T_{\rm true})}
\exp\qty[
-\frac{\qty(T_{\rm rec}-T_{\rm true})^2}
{2\,\delta_c^2(T_{\rm true})}
]\, ,
\end{equation}
which represents the probability density for reconstructing an energy $T_{\rm rec}$ for an event with true nuclear ($c=N$) or electronic ($c=e$) recoil energy $T_{\rm true}$. The channel-dependent Gaussian widths are parametrized as~\cite{XENON:2020iwh,DARWIN:2020bnc,Schumann:2015cpa,Martinez-Mirave:2024hfd}
\begin{equation}\label{eq:energy-resolution}
\frac{\delta_c(T_{\rm true})}{\mathrm{keV}}
=
\begin{cases}
0.069
+0.232\sqrt{\dfrac{T_{\rm true}}{\mathrm{keV}}}
+0.077\dfrac{T_{\rm true}}{\mathrm{keV}},
& \text{for {\cevns} } (c=N)\,,
\\[4mm]
0.3171\sqrt{\dfrac{T_{\rm true}}{\mathrm{keV}}}
+0.0015\dfrac{T_{\rm true}}{\mathrm{keV}},
& \text{for {\eves} } (c=e)\,.
\end{cases}
\end{equation}

The reconstructed differential event spectrum is then obtained by convolving the true-recoil spectrum with the detector response and multiplying by the channel-dependent detection efficiency $\epsilon_c(T_{\rm rec})$,
\begin{equation}\label{eq:reconstructed-rate}
\frac{\dd R_c^{\rm rec}}{\dd T_{\rm rec}}
=
\epsilon_c(T_{\rm rec})
\int_0^\infty
G_c(T_{\rm rec}\mid T_{\rm true})
\frac{\dd R_c}{\dd T_{\rm true}}\,
\dd T_{\rm true}\, ,
\end{equation}
where $\dd R_c/\dd T_{\rm true}$ is the corresponding true-recoil differential event spectrum defined in Eq.~\eqref{eq:dRdT}.

For electronic recoils, our baseline detector-response model uses the efficiency values extracted from Ref.~\cite{XENON:2022ltv}. It can also be accurately described using the arctangent parametrization
\begin{equation}\label{eq:analytic-efficiency}
\epsilon_e(T_{\rm rec})
=
\epsilon_\infty\frac{2}{\pi}
\arctan\qty[
\qty(
\frac{\max(T_{\rm rec}-T_0,0)}
{T_{50}-T_0}
)^p
]\, ,
\end{equation}
where $\epsilon_\infty$ is the asymptotic efficiency, $T_0$ is the turn-on energy, $T_{50}$ is the energy at which the efficiency reaches half of its asymptotic value, and $p$ controls the steepness of the turn-on. We fix the turn-on energy to $T_0=0.01\,\mathrm{keV}$ and fit the remaining parameters to the extracted electronic-recoil efficiency values, obtaining the reference best-fit values $\epsilon_\infty^0=0.809$, $T_{50}^0=1.460\,\mathrm{keV}$, and $p^0=4.898$. 

For nuclear recoils, we assume unit acceptance above a fixed reconstructed-energy threshold $T_N^{\rm th}$ and zero acceptance below it~\cite{Martinez-Mirave:2024hfd}. The corresponding efficiency is therefore
\begin{equation}\label{eq:nuclear-efficiency}
\epsilon_N(T_{\rm rec}) = \Theta\qty(T_{\rm rec}-T_N^{\rm th})\, ,
\end{equation}
where in our baseline analysis we adopt $T_N^{\rm th}=0.5\,\mathrm{keV}$. 

\begin{figure}[t!]
%\begin{center}
\includegraphics[width=0.9\textwidth]{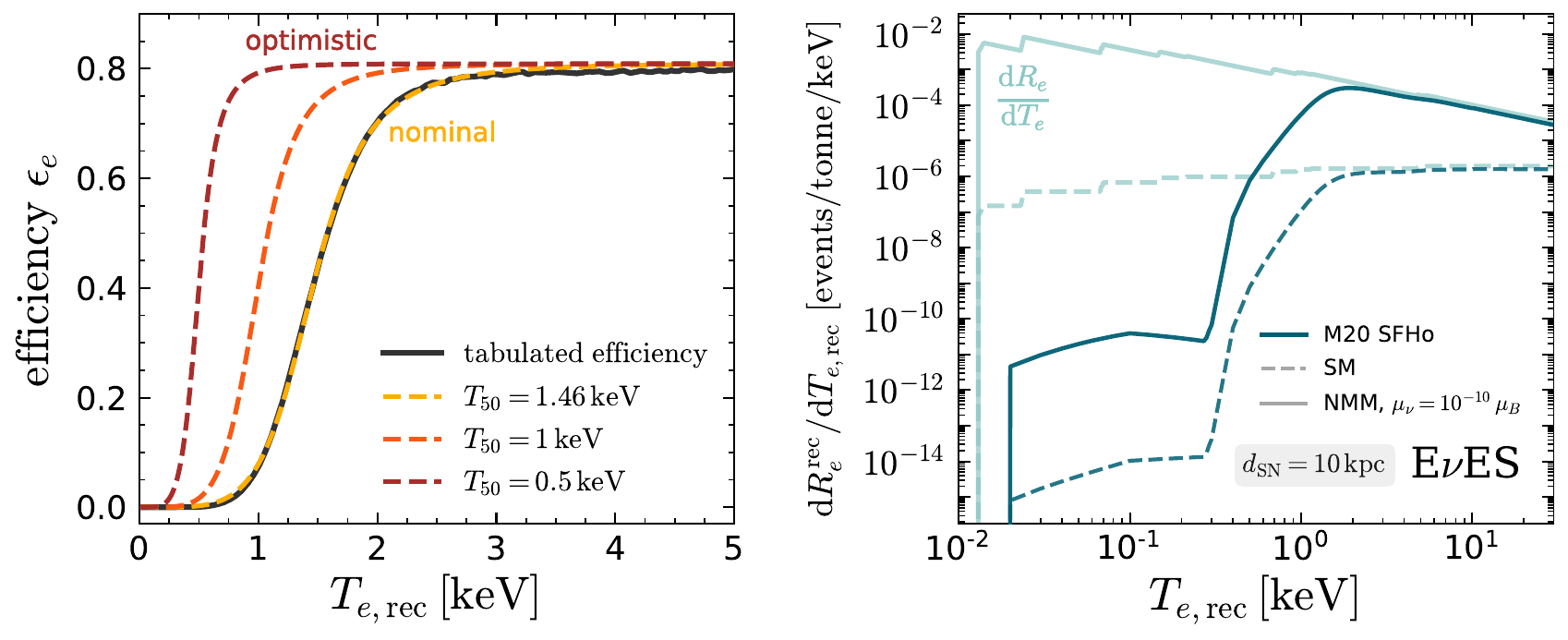}
%\end{center}
\caption{\label{fig:dRdTEFFRES} Electronic-recoil efficiency $\epsilon_e$ (left panel) and differential {\eves} event spectra (right panel). In the left panel, the black curve represents the extracted efficiency from Ref.~\cite{XENON:2022ltv}, while the light-orange, red, and dark-red curves show the arctangent parametrization for $T_{50}=1.46\,{\rm keV}$ (best fit and nominal benchmark), $1\,{\rm keV}$, and $0.5\,{\rm keV}$ (optimistic benchmark), respectively. 
In the right panel, we consider the M20 SFHo supernova simulation at $d_{\rm SN}=10\,{\rm kpc}$. Dashed curves show the SM contribution, while solid curves show the NMM contribution evaluated at $\mu_\nu=10^{-10}\,\mu_B$. The dark-blue curves show the reconstructed spectra as functions of $T_{e,\rm rec}$ after accounting for energy smearing and detection efficiency. For reference, the light-blue curves show the corresponding true-recoil spectra as functions of $T_e$ before detector effects.}
\end{figure}

The left panel of Fig.~\ref{fig:dRdTEFFRES} shows the {\eves} detection efficiency $\epsilon_e$ as a function of the reconstructed electron-recoil energy $T_{e,\rm rec}$. The black solid curve represents the extracted efficiency~\cite{XENON:2022ltv}, while the light-orange dashed curve shows the best fit obtained with the arctangent parametrization of Eq.~\eqref{eq:analytic-efficiency}. 
This fit yields $T_{50}^{0}=1.460\,\mathrm{keV}$ and defines our nominal electron-recoil efficiency benchmark. For nuclear recoils, the corresponding nominal threshold is $T_N^{\rm th}=0.5\,\mathrm{keV}$. To illustrate the effect of an earlier rise toward the electron-recoil efficiency plateau, we also show the analytic efficiency for $T_{50}=1\,\mathrm{keV}$ (red) and $T_{50}=0.5\,\mathrm{keV}$ (dark red), keeping $\epsilon_\infty$, $T_0$, and $p$ fixed at their best-fit values. The latter choice, combined with the nuclear-recoil threshold $T_N^{\rm th}=0.1\,\mathrm{keV}$, defines the optimistic detector-efficiency benchmark used in Sec.~\ref{sec:results}.

In the right panel of Fig.~\ref{fig:dRdTEFFRES}, we show the reconstructed differential {\eves} event spectra as functions of the reconstructed electron-recoil energy $T_{e,\rm rec}$, considering the M20 SFHo supernova simulation at a distance $d_{\rm SN}=10\,{\rm kpc}$. Dashed lines represent the SM contribution, while solid lines represent the NMM contribution evaluated at $\mu_\nu=10^{-10}\,\mu_B$. The dark-blue curves show the reconstructed spectra $\dd R_e^{\rm rec}/\dd T_{e,\rm rec}$ obtained after applying the detector response in Eq.~\eqref{eq:reconstructed-rate}. For reference, the light-blue curves show the corresponding true-recoil spectra $\dd R_e/\dd T_e$, plotted as functions of $T_e$ on the same numerical energy scale. These true-recoil spectra correspond to the M20 SFHo curves shown in the right panel of Fig.~\ref{fig:diffevntrate}. The comparison illustrates both the suppression of the low-energy electron-recoil spectrum by the detection efficiency and the redistribution of events produced by the finite energy resolution. We do not display the corresponding {\cevns} spectra, since the reconstructed spectra are visually similar to those shown in the left panel of Fig.~\ref{fig:diffevntrate}, with the main visible difference being the hard efficiency cutoff, which sets the event spectrum to zero below $T_{N,\rm rec}^{\rm th}$.

%%%%%%%%%%%%%%%%%%%%%%%%%%%%%%%%%%%%%%%%%%%%%%%%%%%%%%
%%%%%%%%%%%%%%%%%%%%%%%%%%%%%%%%%%%%%%%%%%%%%%%%%%%%%%

\section{Statistical Framework} \label{sec:stat}

We perform a binned spectral analysis using the reconstructed-energy spectra defined in Eq.~\eqref{eq:reconstructed-rate}. For an interaction channel $c=N,e$, corresponding to {\cevns} and {\eves}, respectively, the expected number of events from contribution $X={\rm SM},{\rm NMM}$ in reconstructed-energy bin $i$ is
\begin{equation}\label{eq:Nbins}
 N_c^{X,i}  = \mathcal{N}_{\rm ton}
 \int_{T_{\rm rec}^{i}}^{T_{\rm rec}^{i+1}}
 \frac{\dd R_c^{X,\rm rec}}{\dd T_{\rm rec}}\, \dd T_{\rm rec} \, ,
\end{equation}
where $\mathcal{N}_{\rm ton}$ is the xenon detector target mass expressed in tonnes. We consider the reconstructed-energy interval $0.01\leq T_{\rm rec}\leq29.9\,{\rm keV}$ and employ 59 variable-width energy bins. Finer bins are used at low recoil energies, where the NMM contribution varies most rapidly, while wider bins are adopted at higher energies. The expected number of events in bin $i$ can then be written as
\begin{equation}\label{eq:expected-bin-counts}
 \lambda_c^i(\mu_\nu,\boldsymbol{\eta}) = N_c^{{\rm SM},i}(\boldsymbol{\eta}) + \qty(\frac{\mu_\nu}{\mu_{\rm ref}})^2  N_c^{{\rm NMM},i}  \qty(\mu_{\rm ref},\boldsymbol{\eta}) \, ,
\end{equation}
where $\boldsymbol{\eta}$ denotes the set of nuisance parameters, which will be discussed below. We evaluate the NMM spectral template at the reference value $\mu_{\rm ref}=10^{-10}\,\mu_B$ and use the quadratic dependence of the NMM cross section on $\mu_\nu$ to obtain the prediction for other magnetic-moment values. Note also that since the SN burst lasts only ${\cal O}(10)\,{\rm s}$, the expected number of background events is very small, such that background contributions can be neglected~\cite{Lang:2016zhv}. 

The Asimov data set for an injected parameter point $(\mu_\nu^{\rm true},\boldsymbol{\eta}^{\rm true})$ is defined as 
\begin{equation}\label{eq:asimov-data}
 n_{c}^{i,\mathrm{A}}  = \lambda_{c}^{i} \qty(\mu_\nu^{\rm true},\boldsymbol{\eta}^{\rm true}) \, .
\end{equation}
For the SM-only hypothesis used to derive the expected upper limit, we take $(\mu_\nu^{\rm true},\boldsymbol{\eta}^{\rm true}) =(0,\mathbf{0})$, where $\boldsymbol{\eta}^{\rm true}=\mathbf{0}$ denotes the nominal values of the nuisance parameters in the pull parametrization. Consequently, $n_{c}^{i,\mathrm{A}} =N_{c}^{{\rm SM},i}(\mathbf{0})$.
Since the expected number of events can be small in some reconstructed-energy bins, we employ the Poissonian least-squares function
\begin{equation}\label{eq:poisson-chi2}
 \chi^2(\mu_\nu, \boldsymbol{\eta}) =  
 2   \sum_{c=N,e} \sum_i 
 \left[ \lambda_{c}^i(\mu_\nu,\boldsymbol{\eta})
 - n_{c}^{i,\mathrm A} + n_{c}^{i,\mathrm A}
 \ln\qty( \frac{n_{c}^{i,\mathrm A}} {\lambda_{c}^i(\mu_\nu,\boldsymbol{\eta})})
 \right] + \sum_k \eta_k^2 \, .
\end{equation}
The nuisance parameters $\eta_k$ are defined as independent standardized Gaussian pulls, such that $\eta_k=0$ corresponds to the nominal parameter value and $|\eta_k|=1$ to a one-standard-deviation variation. We describe in detail the nuisance parameters in Sec.~\ref{sec:nuisance}.

To derive a limit, we profile over the nuisance parameters at each fixed value of the magnetic moment,
\begin{equation}\label{eq:profiled-chi2}
 \chi^2_{{\rm prof}}(\mu_\nu) = \min_{\boldsymbol{\eta}}
 \chi^2(\mu_\nu,\boldsymbol{\eta}) \, .
\end{equation}
The corresponding profile-likelihood-ratio statistic is
\begin{equation}\label{eq:profile-statistic}
 \Delta \chi^2 \equiv \chi^2_{{\rm prof}}(\mu_\nu) - \chi^2_{{\rm prof}}(\widehat{\mu}_\nu) \, ,
 \qquad  \widehat{\mu}_\nu = \underset{\mu_\nu\geq0}{\operatorname{arg\,min}}\,
 \chi^2_{{\rm prof}}(\mu_\nu) \, .
\end{equation}
Here, $\widehat{\mu}_\nu$ denotes the value of the NMM that minimizes the profiled least-squares function. For the SM-only Asimov data set, the best-fit value is simply $\widehat{\mu}_\nu=0$. The profiled one-parameter upper limit at $90\%$ confidence level is then obtained by solving 
\begin{equation}\label{eq:mu-upper-limit}
 \Delta \chi^2 \qty(\mu_\nu^{90})=2.71 \, .
\end{equation}
The prescription described above corresponds to the joint analysis of the {\cevns} and {\eves} channels. We also perform separate analyses of the two channels by restricting the channel sum in Eq.~\eqref{eq:poisson-chi2} to either $c=N$ or $c=e$ and repeating the same procedure.

\subsection{Nuisance parameters} \label{sec:nuisance}

For the nuisance analysis, we consider four nuisance parameters: a common total-emitted-energy normalization, a common mean-neutrino-energy scale, the half-plateau energy $T_{50}$ of the analytic arctangent {\eves} efficiency in Eq.~\eqref{eq:analytic-efficiency}, and the {\cevns} detection threshold $T_N^{\rm th}$ of Eq.~\eqref{eq:nuclear-efficiency}. To define the first two nuisance variations, we independently fit the time-integrated M20 SFHo fluence of each neutrino species using the pinched-spectrum parametrization of Eqs.~\eqref{eq:pinched-spectrum} and~\eqref{eq:fluence}.  This procedure determines a nominal set of parameters $\{E_{{\rm tot},\beta}^{0}, \langle E_{\nu_\beta}\rangle^0,\alpha_\beta^0\}$ for each neutrino species $\nu_\beta$.

The fitted spectra are then used to construct variations around the nominal simulation prediction. More precisely, we define the nuisance-dependent fluence as
\begin{equation}\label{eq:fluence-morphing}
 \frac{\dd F_{\nu_\beta}}{\dd E_\nu}
 (E_\nu;\boldsymbol{\eta})
 =
 \frac{\dd F_{\nu_\beta}^{\rm sim}}{\dd E_\nu}
 \frac{
 \dd F_{\nu_\beta}^{\rm fit}
 (E_\nu;\boldsymbol{\eta})/\dd E_\nu
 }{
 \dd F_{\nu_\beta}^{\rm fit}
 (E_\nu;\mathbf 0)/\dd E_\nu
 } \, ,
\end{equation}
where the first factor is the time-integrated differential fluence obtained directly from the simulation, while the ratio of fitted fluences acts as a deformation factor encoding the nuisance-parameter variations. Hence, for $\boldsymbol{\eta}=\mathbf 0$, the resulting fluence coincides exactly with the M20 SFHo simulation.

We collect the four nuisance parameters in the vector $\boldsymbol{\eta}=(\eta_L,\eta_E,\eta_{e}, \eta_{N})$. Each $\eta_k$ is a dimensionless standardized Gaussian pull, with $\eta_k=0$ corresponding to the nominal model and $\eta_k=\pm1$ to a variation of approximately one standard deviation. To map these pulls onto the corresponding positive physical parameters, we use a multiplicative lognormal parametrization, $\theta_k(\eta_k) = \theta_{k}^{0}\exp\qty(s_k \, \eta_k)$, where $\theta_{k}^{0}$ is the nominal value and $s_k$ specifies the assumed fractional uncertainty. Therefore, in the present analysis we define the nuisance-dependent parameters as
\begin{equation} \label{eq:nuisance_def}
\begin{aligned}
 E_{{\rm tot},\beta}(\eta_L)
 &=
 E_{{\rm tot},\beta}^{0}
 \exp\qty(s_L \, \eta_L) \, ,\\
 \ang{E_{\nu_\beta}}(\eta_E)
 &=
 \ang{E_{\nu_\beta}}^0
 \exp\qty(s_E \, \eta_E) \, ,\\
 T_{50}(\eta_{e})
 &=
 T_{50}^{0}
 \exp\qty(s_{e} \, \eta_{e}) \, , \\
 T_N^{\rm th}(\eta_{N})
 &=
 T_N^{\rm th, 0}
 \exp\qty(s_{N} \, \eta_{N}) \, .
\end{aligned}    
\end{equation}

This completes the description of the statistical framework adopted in our analysis. In the following section, we define the different benchmark scenarios, specify the corresponding nuisance-parameter priors, and present our sensitivity projections, including the expected upper limits on the NMM.

%%%%%%%%%%%%%%%%%%%%%%%%%%%%%%%%%%%%%%%%%%%%%%%%%%%%%%
%%%%%%%%%%%%%%%%%%%%%%%%%%%%%%%%%%%%%%%%%%%%%%%%%%%%%%

\section{Results and Discussion} \label{sec:results}

\subsection{Benchmark scenarios and expected limits}
\label{sec:benchmark-results}

We first compute the expected NMM upper limit for a reference configuration consisting of the M20 SFHo supernova simulation, a supernova distance of $d_{\rm SN}=10\,{\rm kpc}$, and a xenon target mass of $40$ tonnes\footnote{Although we assume normal neutrino mass ordering throughout the analysis, we have verified that adopting inverted ordering leaves the resulting limits unchanged at the quoted precision. The ordering affects only the flavor-dependent SM {\eves} contribution, which is subdominant for the NMM sensitivity, making its effect negligible.}. We consider two benchmark detector-efficiency scenarios, specifying separate assumptions for electronic and nuclear recoils. In the nominal scenario, the electronic-recoil efficiency is the one extracted from Ref.~\cite{XENON:2022ltv}, which is also accurately described by the analytic arctangent parametrization in Eq.~\eqref{eq:analytic-efficiency}, with the best-fit value $T_{50}^{0}=1.46\,{\rm keV}$. The corresponding nuclear-recoil threshold is $T_N^{\rm th,0}=0.5\,{\rm keV}$. The analytic representation of the electronic-recoil efficiency is used whenever $T_{50}$ is treated as a nuisance parameter. The optimistic low-threshold scenario is instead defined by setting $T_{50}^{0}=0.5\,{\rm keV}$ for electronic recoils and $T_N^{{\rm th},0}=0.1\,{\rm keV}$ for nuclear recoils. In both scenarios, the remaining parameters of the electronic-recoil efficiency, $\epsilon_\infty$, $T_0$, and $p$, are fixed at the best-fit values reported in Sec.~\ref{sec:DetResp}.

\begin{figure}[t!]
%\begin{center}
\includegraphics[width=0.95\textwidth]{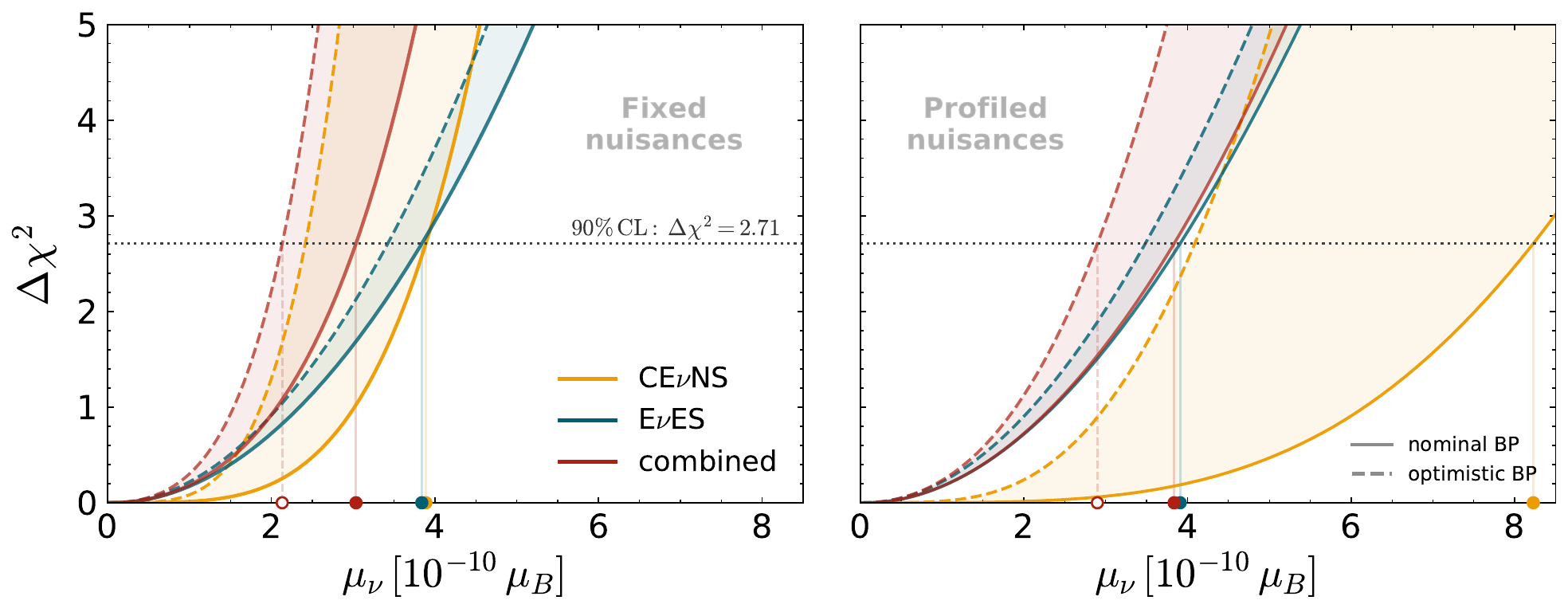}
%\end{center}
\caption{\label{fig:munulim} $\Delta\chi^2$ as a function of the neutrino magnetic moment  $\mu_\nu$ for the SM-only Asimov data set, with the nuisance parameters fixed at their nominal values (left) and profiled (right). The orange, blue, and red curves correspond to the {\cevns}, {\eves}, and joint analyses, respectively. Solid (dashed) curves represent the nominal (optimistic) efficiency benchmark scenario, while the shaded regions span the difference between the two efficiency assumptions. The horizontal line indicates the $90\%$ confidence-level criterion, $\Delta\chi^2=2.71$, and the corresponding upper limits $\mu_\nu^{90}$ are marked on the horizontal axis.}
\end{figure}

Figure~\ref{fig:munulim} shows the likelihood-ratio statistic $\Delta\chi^2$, defined in Eq.~\eqref{eq:profile-statistic}, as a function of the effective neutrino magnetic moment $\mu_\nu$ for the SM-only Asimov data set. In the left panel, all nuisance parameters are fixed at their nominal values.
In the right panel, we profile over the common emitted-energy normalization, the common mean-neutrino-energy scale, the electron recoil efficiency half-plateau energy $T_{50}$, and the nuclear-recoil detection threshold $T_N^{\rm th}$, as described in Sec.~\ref{sec:nuisance}. This comparison quantifies the impact of uncertainties related to the supernova neutrino emission and detector efficiency on the projected NMM upper limit. For the profiled analysis, we define our benchmark nuisance-prior configuration using the parametrization of Eq.~\eqref{eq:nuisance_def}, with fractional prior widths $s_L=0.20$, $s_E=0.10$, $s_e=0.20$, and $s_N=0.20$. 
Note that the {\cevns} limit is more strongly weakened by nuisance profiling because the additional NMM contribution can be partially compensated, for instance, by a lower SN luminosity normalization. This degeneracy is considerably weaker for {\eves}, where the smaller SM contribution means that compensating the NMM-induced excess would require a much larger variation of the luminosity normalization.
We also note that the assumed uncertainty of approximately 20\% on the efficiency priors is a conservative choice, since dedicated low-energy calibration measurements may allow for a more precise determination of the detector efficiency.

In both panels, solid and dashed curves correspond to the nominal and optimistic efficiency benchmarks, respectively, characterized by $(T_{50}^{0},T_N^{{\rm th},0})=(1.46,0.5)\,{\rm keV}$ and $(0.5,0.1)\,{\rm keV}$. The shaded regions indicate the variation between these two detector-response assumptions. The colors denote limits obtained using only {\cevns} (orange), only {\eves} (blue), or the joint analysis of both channels (red). The horizontal line marks the threshold $\Delta\chi^2=2.71$ used to determine the $90\%$ confidence-level upper limit according to Eq.~\eqref{eq:mu-upper-limit}. The corresponding values of $\mu_\nu^{90}$ are indicated on the horizontal axis by vertical lines and circular markers and are summarized in Table~\ref{tab:munu-limits}. The substantial improvement in the {\cevns} limit for the optimistic benchmark is expected. As illustrated in Fig.~\ref{fig:diffevntrate}, the NMM contribution increases strongly toward lower nuclear-recoil energies, making the limit particularly sensitive to the adopted nuclear-recoil threshold.

\begin{figure}[t!]
%\begin{center}
\includegraphics[width=0.55\textwidth]{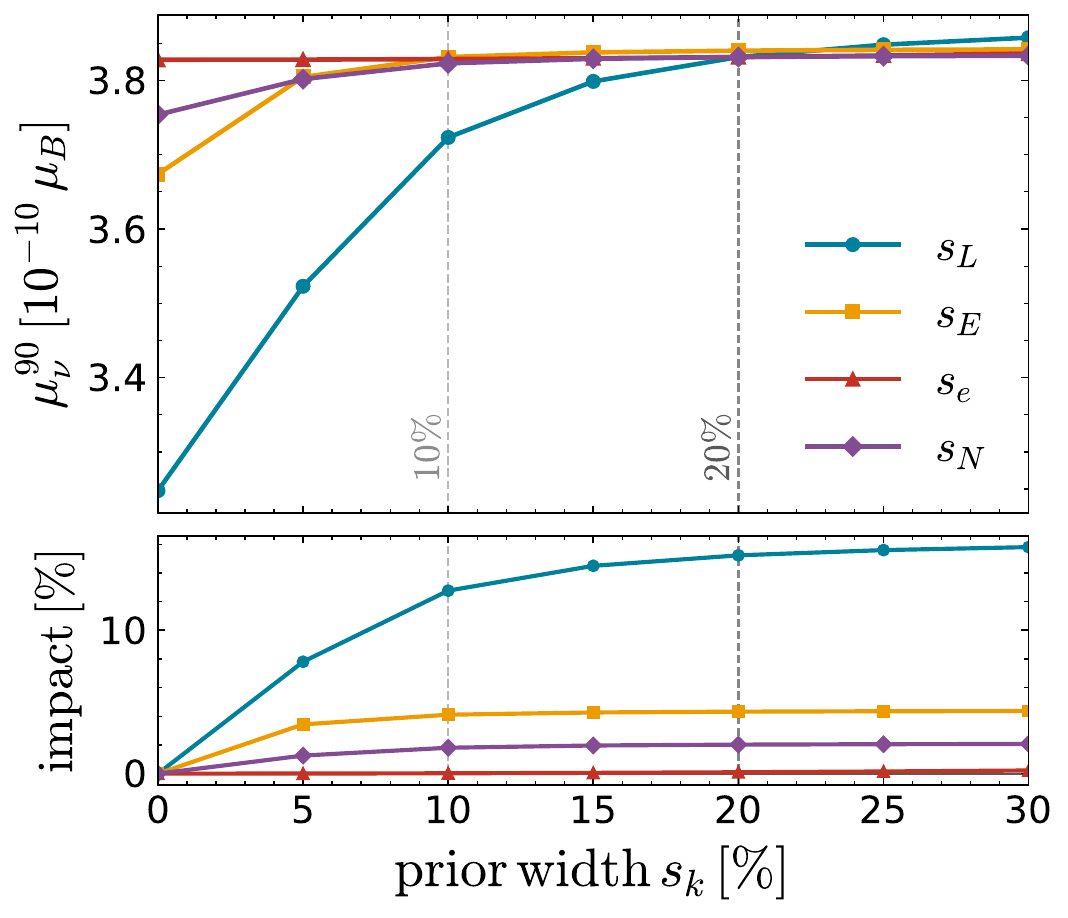}
%\end{center}
\caption{\label{fig:priors}
Expected $90\%$ C.L. upper limit on the NMM, $\mu_\nu^{90}$ (upper panel), and conditional nuisance-parameter impact (lower panel), as functions of the assumed prior width $s_k$. The curves correspond to the common total-emitted-energy normalization $s_L$ (blue), common mean-neutrino-energy scale $s_E$ (orange), electronic-recoil efficiency parameter $s_{e}$ (red), and nuclear-recoil detection threshold $s_N$ (purple). Each prior width is varied individually, while the other three are fixed at their benchmark values and their associated nuisance parameters remain profiled.
}
\end{figure}

The results in Table~\ref{tab:munu-limits} show that profiling over the four nuisance parameters weakens the joint expected upper limit in the nominal BP by approximately $26\%$. To identify the dominant source of this effect, we repeat the profiled analysis while fixing one nuisance parameter at a time. Fixing the common emitted-energy normalization improves the limit by $15.4\%$, while fixing the common mean-energy scale improves it by $4.24\%$. The corresponding improvements obtained by fixing the nuclear-recoil threshold $T_N^{\rm th}$ and the electronic-recoil efficiency parameter $T_{50}$ are $1.95\%$ and $0.10\%$, respectively. The common emitted-energy normalization therefore constitutes the dominant nuisance parameter, followed by the mean-energy scale. To investigate the dependence of these results on the assumed prior widths $s_k$, the upper panel of Fig.~\ref{fig:priors} shows the expected $90\%$ confidence-level NMM upper limit as a function of the prior width assigned to each nuisance parameter. Each width is varied individually while the remaining prior widths are held at their benchmark values. The lower panel shows the corresponding conditional impact of each nuisance parameter, obtained by comparing the fully profiled limit with the limit found after fixing that nuisance parameter while the other three remain profiled.

\begin{table}[t!]
\centering
\begin{tabular}{
l
c @{\hspace{0.7cm}} c
@{\hspace{1.2cm}}
c @{\hspace{0.7cm}} c
}
\toprule
\textbf{Channel}
& \multicolumn{4}{c}{
$\mu_\nu^{90}\,[10^{-10}\,\mu_B]$
} \\
\cmidrule{2-5}
&
\multicolumn{2}{c}{Fixed nuisances}
&
\multicolumn{2}{c}{Profiled nuisances} \\
\cmidrule{2-3}
\cmidrule{4-5}
&
Nominal BP
& Optimistic BP
& Nominal BP
& Optimistic BP \\
\midrule
{\cevns}
& 3.89
& 2.42
& 8.23
& 4.09 \\

{\eves}
& 3.84
& 3.42
& 3.91
& 3.48 \\

Joint analysis
& 3.03
& 2.13
& 3.84
& 2.90 \\
\bottomrule
\end{tabular}
\caption{\label{tab:munu-limits}
Expected $90\%$ confidence-level upper limits on the neutrino magnetic moment for the nominal and optimistic efficiency benchmark scenarios. The limits are expressed in units of $10^{-10}\,\mu_B$ and are shown for the {\cevns}-only, {\eves}-only, and joint analyses, with the nuisance parameters either fixed at their nominal values or profiled according to Eq.~\eqref{eq:nuisance_def}. All limits assume an SM-only Asimov data set. 
}
\end{table}

\subsection{Dependence on the supernova and detector configuration}

\begin{figure}[t!]
%\begin{center}
\includegraphics[width=0.9\textwidth]{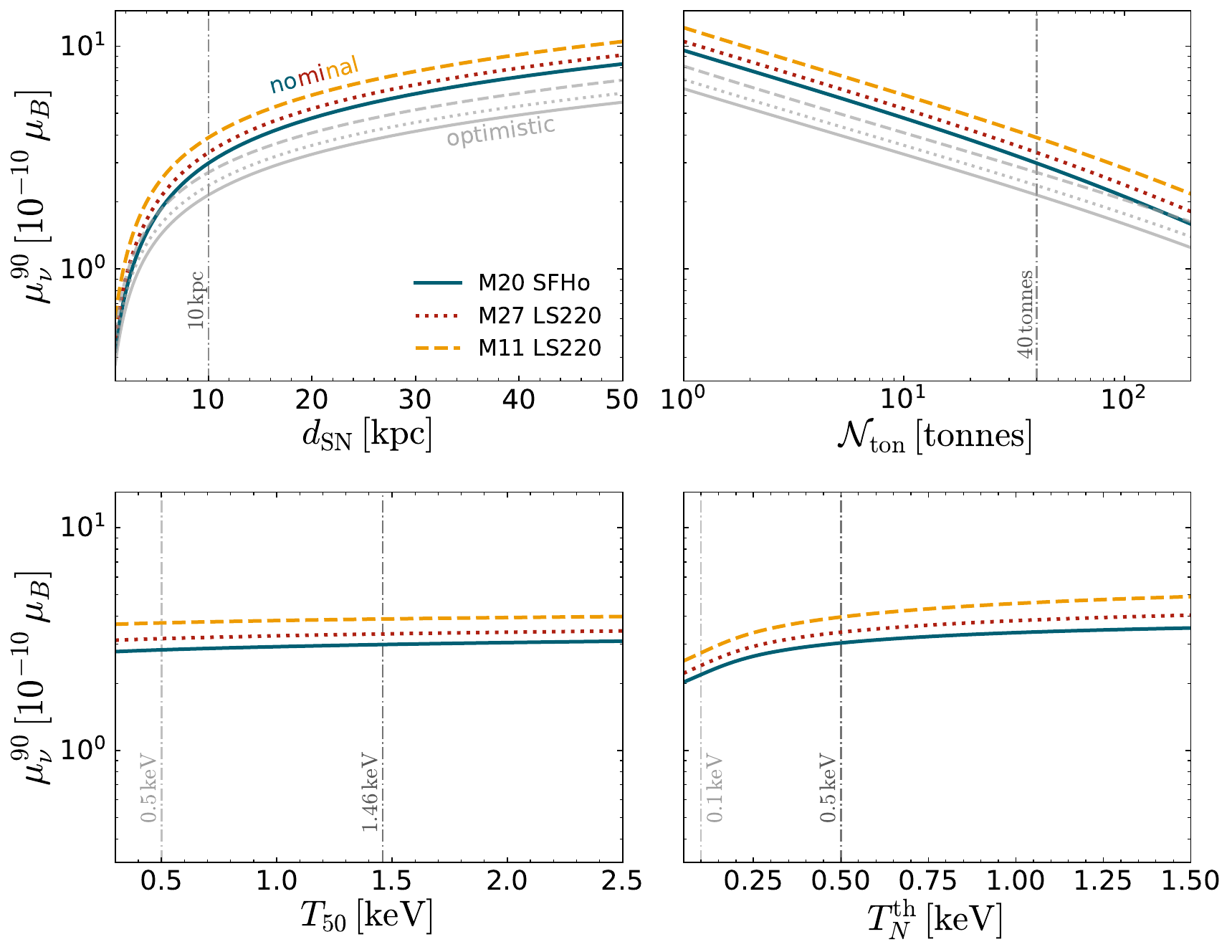}
%\end{center}
\caption{\label{fig:NMMlimdNeff}
Expected $90\%$ confidence-level upper limits $\mu_\nu^{90}$ from the joint
{\cevns} and {\eves} analysis as functions of the supernova distance
$d_{\rm SN}$ (upper left), xenon fiducial mass $\mathcal{N}_{\rm ton}$
(upper right), electronic-recoil efficiency parameter $T_{50}$ (lower left),
and nuclear-recoil detection threshold $T_N^{\rm th}$ (lower right).
Line styles identify the three supernova models. In the upper panels, colored
curves correspond to the nominal efficiency benchmark
$(T_{50}^{0},T_N^{{\rm th},0})=(1.46,0.5)\,\mathrm{keV}$, while gray curves
correspond to the optimistic benchmark
$(T_{50}^{0},T_N^{{\rm th},0})=(0.5,0.1)\,\mathrm{keV}$. All other inputs are fixed at their benchmark values (see Sec.~\ref{sec:benchmark-results}) and the nuisance parameters are not profiled. Vertical dash-dotted lines mark the benchmark values of the scanned parameter, including both efficiency benchmarks in the lower panels.
}
\end{figure}

We assess how the projected NMM limit depends on the supernova model, source distance, xenon fiducial mass, and detector efficiency. Figure~\ref{fig:NMMlimdNeff} shows the expected $90\%$ confidence-level upper limit $\mu_\nu^{90}$ from the joint {\cevns} and {\eves} analysis as a function of the supernova distance $d_{\rm SN}$ (upper left), xenon fiducial mass $\mathcal{N}_{\rm ton}$ (upper right), electronic-recoil efficiency parameter $T_{50}$ (lower left), and nuclear-recoil detection threshold $T_N^{\rm th}$ (lower right). The line styles identify the three supernova models, as indicated in the upper-left panel. The nuisance parameters are fixed at their nominal values. In the upper panels, the colored curves correspond to the nominal efficiency benchmark, $(T_{50}^{0},T_N^{{\rm th},0})=(1.46,0.5)\,\mathrm{keV}$, while the gray curves correspond to the optimistic one, $(T_{50}^{0},T_N^{{\rm th},0})=(0.5,0.1)\,\mathrm{keV}$. Apart from the quantity displayed on the horizontal axis, all supernova and detector parameters are held at their respective benchmark values. The vertical dash-dotted lines mark the benchmark values of the parameter varied in each panel. For the efficiency parameters, both the nominal and optimistic benchmark values are indicated. 

The dependence of the expected NMM limit on the supernova distance and detector target mass can be understood from the different statistical regimes  relevant for each detection channel. For a fixed supernova model and detector response, the SM and NMM event rates scale with $\mathcal{N}_{\rm ton}/d_{\rm SN}^2$ for both detection channels.
However, in the {\cevns} channel the SM contribution generates an irreducible background for the NMM search, while in the {\eves} channel the SM expectation is essentially zero.
The $\chi^2$ function, defined above, can be expanded in the limit of small NMM contributions, giving
\begin{equation}
\Delta\chi^2_N \simeq
\sum_i \frac{\left(N_N^{\rm NMM,i}\right)^2}{N_N^{\rm SM,i}}
\propto \frac{\mathcal{N}_{\rm ton}}{d_{\rm SN}^2}\mu_\nu^4
\end{equation}
for {\cevns} and 
\begin{equation}
\Delta\chi^2_e \simeq
2\sum_i N_e^{\rm NMM,i}
\propto \frac{\mathcal{N}_{\rm ton}}{d_{\rm SN}^2}\mu_\nu^2
\end{equation}
for {\eves}. The expected upper limits therefore scale as
\begin{equation}
\mu_\nu^{\text{\cevns}}\propto
d_{\rm SN}^{1/2}\mathcal{N}_{\rm ton}^{-1/4},
\quad
\mu_\nu^{\text{\eves}}\propto
d_{\rm SN}\mathcal{N}_{\rm ton}^{-1/2}.
\end{equation}
The scaling behavior of the combined sensitivity interpolates between these two limiting cases, depending on the relative statistical power of the two detection channels.

Finally, while the sensitivity improves considerably with decreasing nuclear-recoil threshold, the dependence on the electronic-recoil efficiency parameter $T_{50}$ is rather weak. This can be understood from the suppression of low-energy electronic recoils by atomic binding effects, as illustrated in Fig.~\ref{fig:dRdTEFFRES}.

\subsection{Nuisance-parameter correlations and robustness}

\begin{figure}[t!]
%\begin{center}
\includegraphics[width=0.9\textwidth]{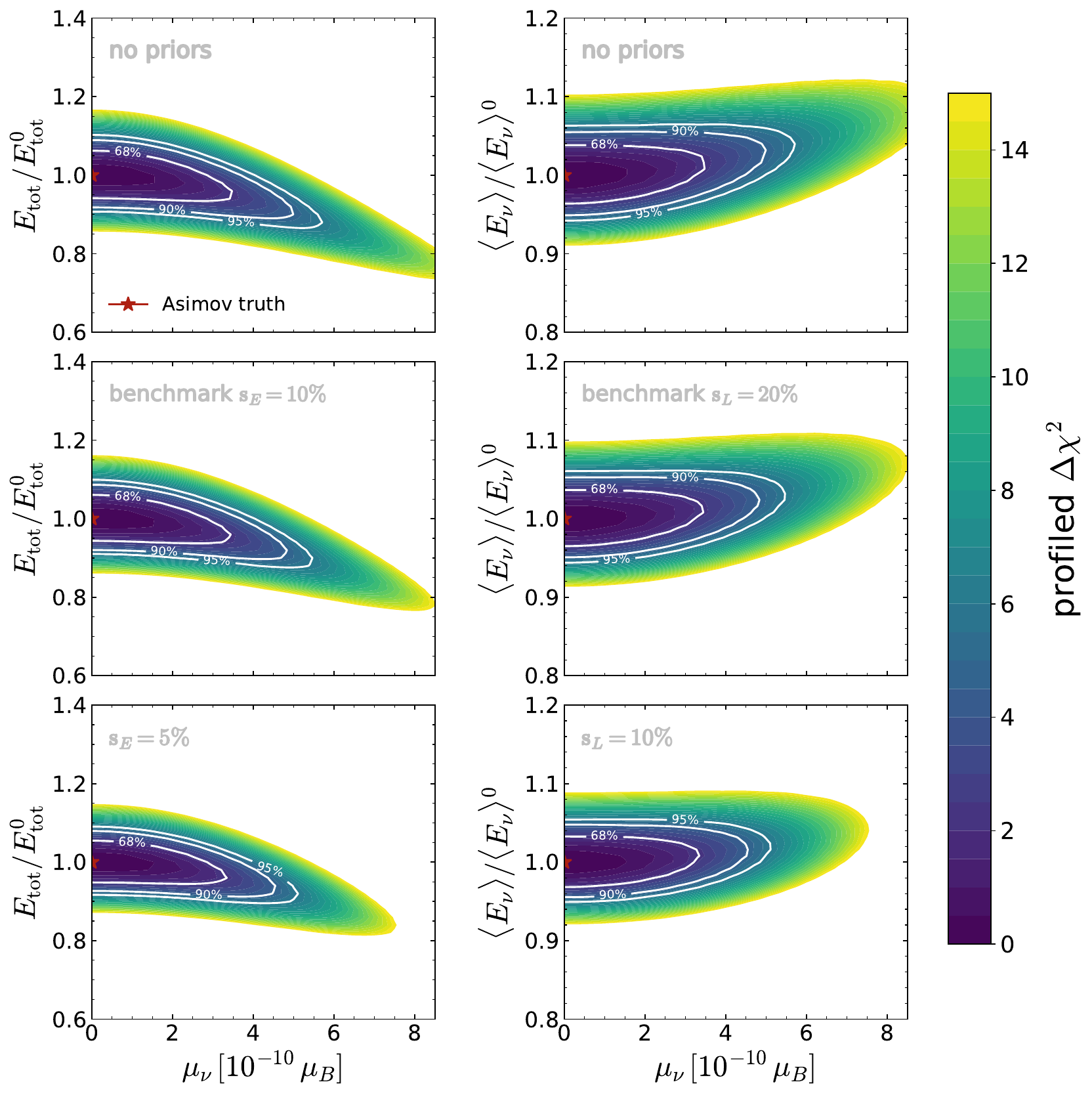}
%\end{center}
\caption{\label{fig:nuisance3d} Two-dimensional projections of the profiled $\Delta\chi^2$ for the SM-only Asimov data set in the $(\mu_\nu,E_{\rm tot}/E_{\rm tot}^{0})$ planes (left panels) and $(\mu_\nu,\langle E_\nu\rangle/\langle E_\nu\rangle^{0})$ planes (right panels). In each panel, the other SN-emission nuisance parameter not displayed is profiled over. The rows correspond to no source priors (top), the benchmark prior widths $(s_L,s_E)=(20\%,10\%)$ (middle), and the stronger-prior choice $(s_L,s_E)=(10\%,5\%)$ (bottom). The red stars mark the SM-only Asimov truth. The color scale gives the value of the profiled $\Delta\chi^2$, while the white contours indicate the asymptotic $68\%$, $90\%$, and $95\%$ confidence regions for the two displayed parameters.
}
\end{figure}

In Sec.~\ref{sec:benchmark-results} we quantified the overall effect of nuisance profiling on the expected NMM limits. We now examine the correlations that contribute to this behavior. We evaluate the likelihood-ratio statistic $\Delta\chi^2$ in the three-dimensional parameter space formed by the common emitted-energy normalization, the common mean-neutrino-energy scale, and the neutrino magnetic moment. This allows us to visualize how variations in the supernova-emission parameters can compensate for changes in the NMM contribution and to assess the stability of the inferred magnetic moment against modifications of the assumed supernova spectrum.

Figure~\ref{fig:nuisance3d} shows two-dimensional projections of the profiled $\Delta\chi^2$ for the SM-only Asimov data set, in the parameter planes formed by the NMM $\mu_\nu$ and each normalized supernova-emission nuisance parameter. The left panels show the $(\mu_\nu,E_{\rm tot}/E_{\rm tot}^{0})$ plane, where $\Delta\chi^2$ is obtained by profiling over the common mean-neutrino-energy scale. The right panels show the $(\mu_\nu,\langle E_\nu\rangle/\langle E_\nu\rangle^{0})$ plane, where $\Delta\chi^2$ is obtained by profiling over the common emitted-energy normalization. In each panel, $\mu_\nu$ is displayed on the horizontal axis and the corresponding normalized nuisance parameter on the vertical axis. The M20 SFHo simulation is used as the reference model, around which the common emitted-energy normalization and mean-neutrino-energy scale are varied. All remaining inputs are fixed at their nominal benchmark values: $d_{\rm SN}=10\,\mathrm{kpc}$, $\mathcal{N}_{\rm ton}= 40$ tonnes, $T_{50}=1.46\,\mathrm{keV}$, and $T_N^{\rm th}=0.5\,\mathrm{keV}$.

The red star marks the SM-only Asimov truth, $\mu_\nu=0$, $E_{\rm tot}/E_{\rm tot}^{0}=1$, and $\langle E_\nu\rangle/\langle E_\nu\rangle^{0}=1$. The color scale represents the profiled $\Delta\chi^2$, while the white contours indicate the asymptotic $68\%$, $90\%$, and $95\%$ confidence regions for the two displayed parameters. The rows illustrate different assumptions for the source priors. In the first row, the emitted-energy normalization and mean-energy scale vary freely within the displayed ranges, without Gaussian prior penalties. The second row adopts our benchmark prior widths, $s_L=20\%$ and $s_E=10\%$, while the third row shows the stronger-prior choice $s_L=10\%$ and $s_E=5\%$.

As can be seen in Fig.~\ref{fig:nuisance3d}, the NMM is anticorrelated with the total emitted-energy normalization and positively correlated with the mean-neutrino-energy scale. The former behavior can be understood because an increase in $\mu_\nu$ enhances the predicted event yield, which can be partially compensated by decreasing the total emitted energy and, therefore, the overall neutrino fluence. The correlation with the mean energy instead results from a spectral-shape effect. At fixed total emitted energy, increasing $\langle E_\nu\rangle$ hardens the neutrino spectrum while reducing the total number of emitted neutrinos, which scales as $E_{\rm tot}/\langle E_\nu\rangle$. The resulting reduction in the neutrino number fluence can partially compensate for the additional low-recoil events produced by increasing $\mu_\nu$, explaining why larger NMM values favor a larger mean-neutrino-energy scale. 

Moreover, the pronounced elongation of the contours along the emitted-energy direction in the left panels is consistent with the common emitted-energy normalization being the dominant nuisance parameter identified in Sec.~\ref{sec:benchmark-results}. The comparison among the rows further illustrates the effect of the adopted priors: stronger prior constraints restrict the parameter variations that can compensate for the NMM contribution, producing less elongated contours and reducing the allowed range of $\mu_\nu$.

\begin{figure}[t!]
%\begin{center}
\includegraphics[width=0.9\textwidth]{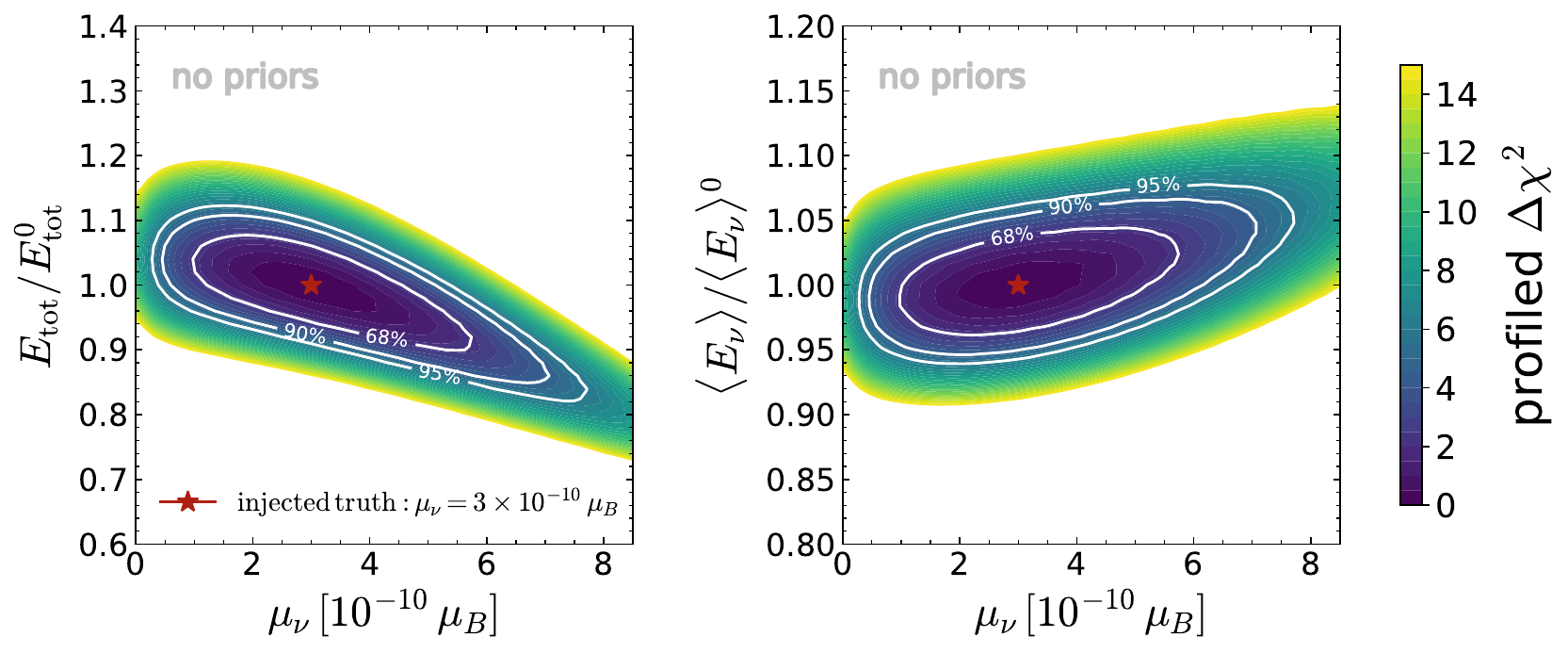}
%\end{center}
\caption{\label{fig:nmminjected}
Two-dimensional projections of the profiled $\Delta\chi^2$ for an Asimov data set with an injected NMM signal $\mu_\nu^{\rm true}=3\times10^{-10}\,\mu_B$. The left panel shows the $(\mu_\nu,E_{\rm tot}/E_{\rm tot}^{0})$ plane after profiling over the common mean-neutrino-energy scale, while the right panel shows the $(\mu_\nu,\langle E_\nu\rangle/\langle E_\nu\rangle^{0})$ plane after profiling over the common emitted-energy normalization. No source priors are imposed. The color scale represents the profiled $\Delta\chi^2$, the white curves indicate the $68\%$, $90\%$, and $95\%$ confidence regions, and the red star marks the injected parameter point.
}
\end{figure}

Finally, Fig.~\ref{fig:nmminjected} shows the same two-dimensional profiled $\Delta\chi^2$ projections as the first row of Fig.~\ref{fig:nuisance3d}, but for an Asimov data set with an injected NMM signal of $\mu_\nu^{\rm true}=3\times10^{-10}\,\mu_B$. The red star marks the injected parameter point. The results illustrate the precision with which the NMM and the SN emission parameters can be simultaneously reconstructed in the absence of external priors. 
The correlations shown in Figs.~\ref{fig:nuisance3d} and~\ref{fig:nmminjected} also illustrate the potential impact of NMMs on the reconstruction of SN properties. Neglecting a nonzero NMM in the analysis could lead to an overestimation of the total emitted energy and an underestimation of the mean neutrino energy.

%%%%%%%%%%%%%%%%%%%%%%%%%%%%%%%%%%%%%%%%%%%%%%%%%%%%%%
%%%%%%%%%%%%%%%%%%%%%%%%%%%%%%%%%%%%%%%%%%%%%%%%%%%%%%

\section{Conclusions} 
\label{sec:conclusions}
Future multi-tonne xenon detectors will provide an opportunity to study neutrinos from the next Galactic supernova. In this work, we have studied the capability of a future experiment to study electromagnetic dipole moments, exploiting its capacity to measure two detection channels, {\cevns} and {\eves}. We have investigated the expected sensitivity accounting for realistic detector responses, different supernova simulations, and astrophysical and detector-related uncertainties.

We have found that a 40-tonne detector will be sensitive to magnetic moments of the order of $(2-8)\times10^{-10}\mu_B$ depending on the detection channel for a supernova at 10~kpc distance. A closer supernova would naturally lead to a stronger sensitivity. We have found that analysis of {\cevns} data is more strongly affected by systematic uncertainties. For {\eves} and for the combined analysis of both channels the bound is remarkably robust. We have identified that the largest impact comes from a correlation with the total emitted neutrino energy. We have also shown that lowering the detection threshold has a more significant impact on the {\cevns} analysis.

Our sensitivity is comparable to that of {\cevns} experiments using reactor neutrinos, while improving upon the bound from COHERENT data by approximately one order of magnitude. It is, however, weaker than the bounds derived from {\eves} data from solar neutrinos at direct detection experiments, which provide the strongest laboratory bounds on magnetic moments to date. Nevertheless, it is important to highlight that supernova neutrinos probe a different combination of fundamental magnetic and electric dipole moments than solar neutrinos, making them an important complementary probe.
In the case of Majorana neutrinos, we find that, to a good approximation, the effective magnetic moment probed by supernova neutrinos is proportional to the norm of the vector of fundamental transition magnetic moments, $\mu_\nu^2\simeq 2/3\,|\boldsymbol{\Lambda}|^2$. 
This allows for a very simple interpretation of the derived sensitivities in terms of the fundamental parameters. Our results highlight the potential of future multi-tonne xenon detectors to contribute to the study of neutrino electromagnetic properties, exploiting the neutrino burst from the next Galactic supernova as a probe of physics beyond the Standard Model.

%%%%%%%%%%%%%%%%%%%%%%%%%%%%%%%%%%%%%%%%%%%%%%%%%%%%%%
%%%%%%%%%%%%%%%%%%%%%%%%%%%%%%%%%%%%%%%%%%%%%%%%%%%%%%

\begin{acknowledgments}

We thank Hans-Thomas Janka and Jakob Hein for providing access to the Garching Core-Collapse Supernova Data Archive~\cite{garching}. This work has been partly funded by the European Union under the Horizon Europe’s Project: 101201278 – DarkSHunt - ERC - 2024 ADG and by the Italian INFN program on Theoretical Astroparticle Physics (TAsP). Views and opinions expressed are however those of the author(s) only and do not necessarily reflect those of the European Union or the European Research Council Executive Agency. Neither the European Union nor the granting authority can be held responsible for them. This research was also supported by the Munich Institute for Astro-, Particle and BioPhysics (MIAPbP) which is funded by the Deutsche Forschungsgemeinschaft (DFG, German Research Foundation) under Germany's Excellence Strategy -- EXC-2094 -- 390783311. ALF was supported by the Funda\c{c}\~ao de Amparo \`a Pesquisa do Estado de S\~ao Paulo (FAPESP) under grant No.~2022/04263-5 during part of this work. ALF thanks the Gran Sasso Science Institute (GSSI) for its hospitality during a research visit in which part of this work was carried out.

\end{acknowledgments}

%%%%%%%%%%%%%%%%%%%%%%%%%%%%%%%%%%%%%%%%%%%%%%%%%%%%%%
%%%%%%%%%%%%%%%%%%%%%%%%%%%%%%%%%%%%%%%%%%%%%%%%%%%%%%

\bibliographystyle{utphys}
\bibliography{bibliography}  

\end{document}